\documentclass[11pt,a4paper]{article}
\usepackage[T1]{fontenc}
\usepackage{lmodern}
\usepackage{microtype}
\usepackage[margin=24mm]{geometry}
\usepackage{amsmath,amssymb,booktabs,array,graphicx,xcolor,caption,enumitem}
\usepackage{tikz}
\usetikzlibrary{arrows.meta}
\usepackage[hidelinks]{hyperref}
\graphicspath{{figures/}}
\definecolor{ink}{HTML}{17364C}
\definecolor{sea}{HTML}{126B64}
\newcommand{\api}[1]{{\small\texttt{#1}}}
\newcommand{\key}[1]{\textbf{\color{ink}#1}}
\usepackage{iftex}
\ifPDFTeX
  \usepackage{CJKutf8}
  \newcommand{\scrollInscription}{\begin{CJK}{UTF8}{gbsn}秘籍\end{CJK}}
\else
  \usepackage[UTF8,scheme=plain,fontset=fandol]{ctex}
  \newcommand{\scrollInscription}{秘籍}
\fi
\setlist[enumerate]{leftmargin=1.7em,itemsep=2pt,parsep=0pt,topsep=4pt}

\hypersetup{pdfauthor={Qin Sun},pdftitle={Vibe-Anime: Making 2D Performances Programmable through a Unified Object Model and Synchronized Spatial Computation},pdfkeywords={Vibe-Anime, Vibe-Anime Engine, programmable 2D performance, performance object model, layered character animation, synchronized spatial computation, motion reuse, AI agents}}
\title{\bfseries\color{ink}Vibe-Anime: Making 2D Performances Programmable through a Unified Object Model and Synchronized Spatial Computation}
\author{Qin Sun\\\small\texttt{ksun22515@gmail.com}}
\date{}
\begin{document}
\maketitle
\vspace{-2em}
\begin{abstract}
\textbf{Vibe-Anime Engine} organizes characters, parts, actions, and constraints as performance objects that can be saved and revised. Authors first stage whole-body motion, then specify local control for a part during a named phase of the action. Synchronized spatial computation means that rendering and spatial queries read one evaluated snapshot of pose, contact, support, ownership, and draw order: a question about who holds a cup and a question about how much of it is visible refer to the state that produced the image. We replay individual controls and remove foreground layers to distinguish ineffective edits from motion hidden in the composite. Four rounds of agent-driven motion-comic production yielded 11 retained shorts totaling 484 seconds. An index-finger press followed the second step of all five character models. In a separate canvas test, all 224 frames outside that step matched their baselines pixel for pixel. Of 272 control and view combinations, 26 hid the target by design. The other 246 changed the isolated part. Of these, 232 changed the composite and 14 became visible only after foreground removal. The representation also covers a non-humanoid assembly and fixed-position handoffs between independently controlled instances. After recasting, adjusting an action, or reframing a shot, the performance can be reused, with its control targets and results still traceable.
\par\smallskip
\noindent\textbf{Keywords}\quad programmable 2D performance, performance object model, layered character animation, synchronized spatial computation, motion reuse, AI agents
\end{abstract}

\section{Introduction}\label{sec:intro}
A character picks up a cup. At the instant the grip takes effect, $10{,}564$\,ms into the performance, the right hand stays at the same coordinates. The cup's bounding box and visible fraction also stay fixed. Yet the hand now holds the cup. A game needs to know when the cup should start following the character. An authoring agent needs to know whether the hand is free. A director wants to see a convincing grasp. Each question concerns the same instant, but each requires different evidence.

\begin{figure}[!htb]
\centering
\includegraphics[width=.327\linewidth]{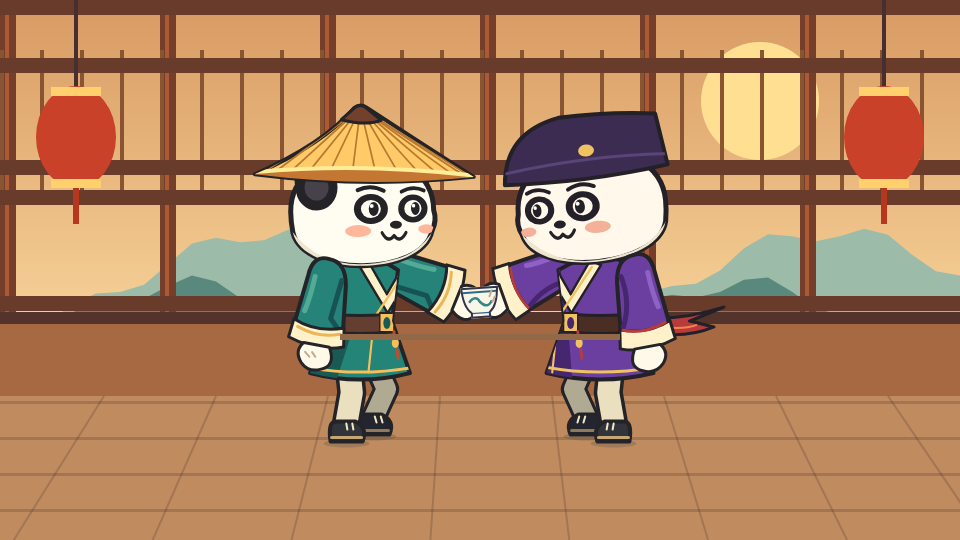}\hfill
\includegraphics[width=.327\linewidth]{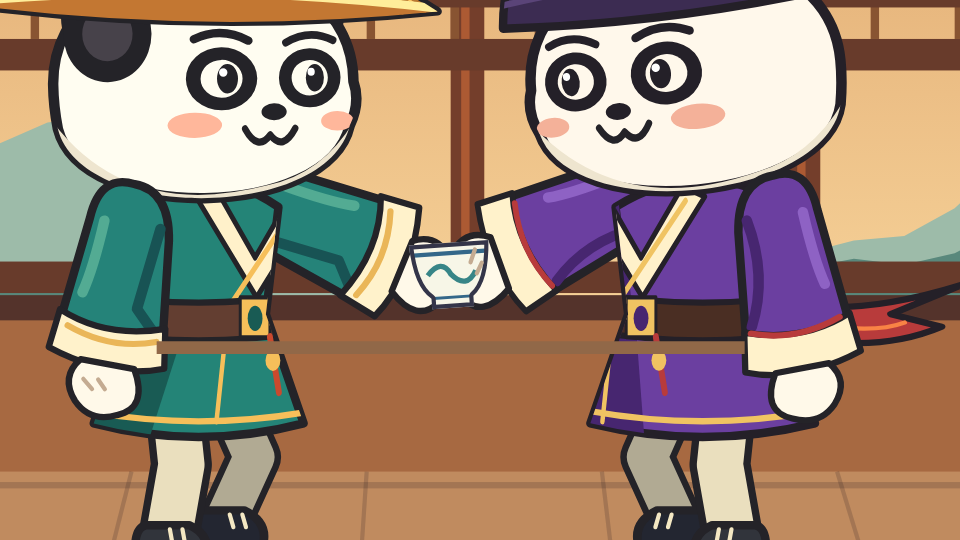}\hfill
\includegraphics[width=.327\linewidth]{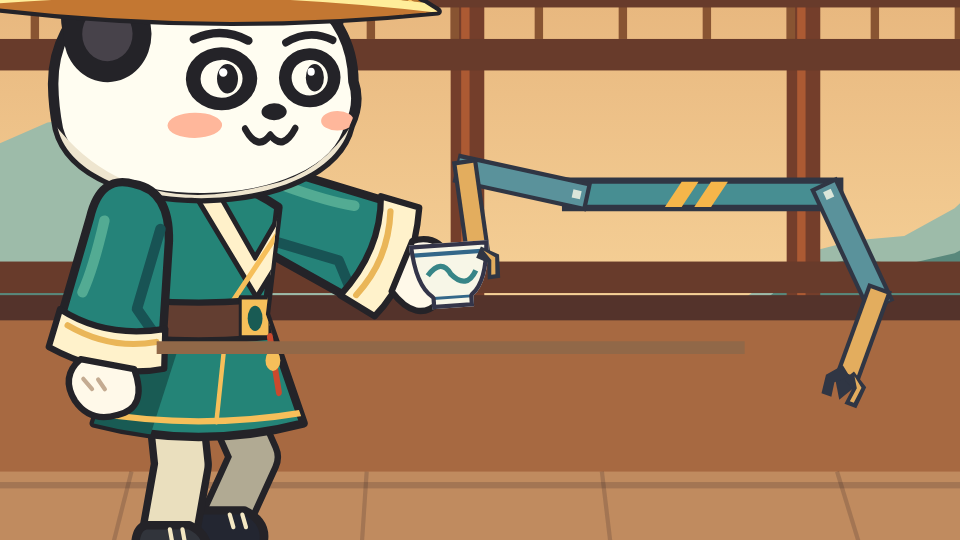}
\caption{The same cup transfer at 1,517\,ms in the interaction extension. From left to right, a wide shot, a cut to a close-up, and a mechanical gripper receiving the cup.}
\label{fig:pass}
\end{figure}

\textbf{How can a drawn performance become an object that programs and agents can address, query, and revise?} Conversation can specify intent. When the result is wrong, however, an agent needs an executable representation to inspect; regenerating the performance would discard the decisions that were already right. A hand can overlap a cup without holding it, and a firmly held cup can disappear behind a sleeve. In a transfer between characters, the recipient and the camera can change independently while the same cup must remain continuous in stage position (Figure~\ref{fig:pass}).

Sarkar and Drosos describe vibe coding as programming through conversation with an AI system~\cite{sarkar2025vibe}. We use \textbf{Vibe-Anime} for a similar process in 2D animation. A creator describes a performance, an agent stages it, and playback informs the next edit. Agents motivate the design and provide our main empirical setting. The representation itself is not agent-specific: scripts and tools build and address performance objects through ordinary program calls. Suppose a director asks a character to run, then adds a light press of the left index finger on the second step. An animator can settle the route and rhythm before choosing a drawing for the hand. A later change of cast can alter the stride and shift the second step in time. Preserving the direction requires retaining the intended part and its place in the larger action.

We built \textbf{Vibe-Anime Engine} around this requirement. The analogy is a browser's document object model: a rendered page remains an addressable, inspectable tree, and a rendered performance here likewise remains an object that can be addressed and inspected after rendering. Part assembly, artwork, and actions are stored separately; skeletal and contact constraints determine the final pose. An author can follow a direction through to the image, or start at a surprising frame and trace it back to the active controls. The studio, command line, and agent interface all use this evaluator.

We make three contributions.
\begin{enumerate}
\item \key{A programmable 2D performance object model.} Modular assembly, action organization, hierarchical addressing, and local editing use one representation. Authors can direct a complex character with a single action or address a joint or surface within one step. Named ports support motion reuse across compatible characters with different proportions.
\item \key{Synchronized spatial computation.} Rendering and spatial queries read one evaluated snapshot, including its final transforms and the side of each event being inspected. Track replay and layer removal distinguish binding failures, constraint effects, and occlusion, giving the author evidence about why an edit did or did not appear.
\item \key{Evidence of reuse across structures and continued editing.} We test motion reuse, multi-view artwork, and continued editing of a finished performance. The model also covers a non-humanoid assembly and fixed-position handoffs. Four rounds of agent-authored motion comics supply the production-scale evidence.
\end{enumerate}

Motion comics exercise the engine throughout a production, from a first script to a revised cut, with timing, contact, and framing interacting in every shot. The authored timeline lets us replay individual decisions. Section~\ref{sec:discussion} discusses the additional requirements of live input.

\section{Related Work}
\paragraph{Reusing motion across characters.}
Gleicher retargets motion under constraints when segment lengths change~\cite{gleicher1998retarget}. Smith et al.\ detect, segment, and rig figures in children's drawings for animation~\cite{smith2023animateddrawings}. Spiritus lets authors select library clips or import BVH motion for layered characters~\cite{sun2025spiritus}. We focus on a local edit whose timing depends on the performer: a finger press keeps its curve and moves to the new character's second step.

\paragraph{Relations among parts.}
Li et al.\ use constraints on occlusion, point attachments, coincident boundaries, and overlap to keep accessories aligned with a moving body~\cite{li2021accessory}. PARSE grounds support and contact in specific parts when solving for 3D object placement~\cite{bai2026parse}. A 2D grasp involves both geometric and pictorial relations. We check who holds the cup, where the hand meets the handle, and which fingers cover it.

\paragraph{Runtime control and artwork selection.}
Spine skins switch attachments on a skeleton~\cite{spineRuntime}. Unity's Sprite Resolver selects a sprite by category and label~\cite{unitySpriteResolver}. Rive binds program data to animation properties and uses conditions to govern state transitions~\cite{riveDataBinding}. These mechanisms let an application change a character's appearance or behavior. When an action spans a change of artwork---the actor turns midway through a gesture---we track which drawing each control binds to, and the solved geometry of that drawing over time.

\paragraph{Point queries and visible effects.}
Spine supports hit testing with polygons attached to bones~\cite{spineRuntime}. Live2D Cubism offers bounding-box and mesh-triangle tests~\cite{live2d2023hitarea}. A mesh can span a hole, and an opaque foreground can hide a valid hit. Our queries map a point through the deformed mesh to source coordinates and distinguish mesh membership, outline membership, and geometric visibility. For example, a point in the opening of a cup handle may lie inside a mesh triangle and outside the painted outline. Controlled redraws measure the actual pixel contribution.

\paragraph{Editable agent decisions.}
AniME coordinates specialist agents to produce long-form animation~\cite{zhang2025anime}. AniMaster exposes cinematic scripts for revision~\cite{yu2026animaster}. Keyframer combines prompts with direct edits to generated CSS animation~\cite{tseng2024keyframer}. OmniScribble lets authors inspect, repair, or regenerate object decompositions and motion plans~\cite{trinh2026omniscribble}. Cudlenco et al.\ check actions against world state during event-graph construction~\cite{cudlenco2026worlds}. These systems expose decisions about the story, scene, or motion. We follow an instruction further, into execution: a valid command can still be cancelled by constraints or hidden by the foreground, and the two cases call for different revisions.

\section{A Programmable Object Model for 2D Performance}\label{sec:architecture}
\subsection{Objects, Parts, and Capabilities}
A \emph{performance object} is the persistent representation of a drawn performance that programs can address and revise. In use it takes four forms. The serializable \emph{Work} $W$ is what authors and programs construct: instances, their assembled parts and named ports, actions, tracks, and constraints. Compilation binds names, checks capabilities, and schedules events, producing a \emph{Program} $P$. Evaluating $P$ at time $t$ on event side $\sigma$ gives a \emph{Snapshot} $S_{t,\sigma}$, which fixes the pose, selected artwork, contact, support, ownership, and draw order. The spatial projection $\Pi$ maps the snapshot to a spatial state $X_{t,\sigma}$ (the Space); the renderer draws the image from the snapshot as well (Eq.~\eqref{eq:state}). Spatial state is therefore read from the evaluated object. It is never reconstructed from pixels.

Instances are addressed by identifier, parts by part path, and ports and actions by name. The assembly or artwork behind an identifier can change; control targets are then re-resolved against the current structure and action phase.

Six operations act on these forms. A caller can \emph{construct} a Work from parts, actions, and tracks; \emph{address} an instance, port, part, beat, phase, or instant by name; and \emph{compose} assemblies, actions, and local edits within a larger performance. It can \emph{query} the snapshot and its spatial state, \emph{revise} a specified track, time interval, or part and re-evaluate to see the effects, and \emph{check} the result: whether an edit took effect, was constrained away, or was hidden in the composite. Because the operations use persistent identifiers, an instruction, its evaluated state, and a later revision can be traced to one another. An edit's target can be specified precisely, but whether its outcome stays local depends on constraint propagation, motion phase, and dependencies (Section~\ref{sec:discussion}).

An instance carries its own state. Its parts supply artwork, local coordinate systems, attachment points, and variants, and its named ports expose attachment sites and actions. A person, a jellyfish, and a gripper can all be represented this way, each exposing only the capabilities it supports. Binding can therefore reject a finger gesture on a rigid hand before rendering.

Structural complexity and control granularity vary independently. A single instruction can move an entire articulated character. Further controls can target an arm, an expression, or the surface of a garment. In time, a target may be a story beat, a phase such as one step, or an instant. For discrete changes, the caller can also choose which side of an event to inspect.

\subsection{From a Beat Script to an Editable Work}
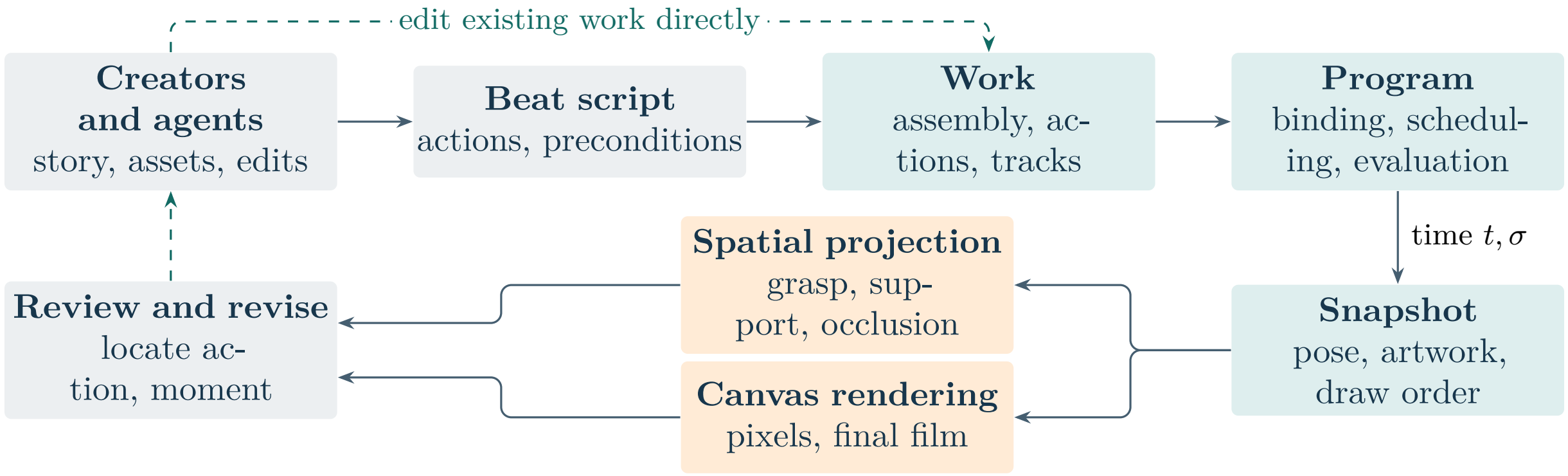
\begin{figure}[!htb]
\centering
\begin{tikzpicture}[x=.01\linewidth,y=1cm,font=\small,
  box/.style={rounded corners=2pt,align=center,minimum height=1.15cm,text width=.207\linewidth,inner xsep=1pt,text=ink},
  link/.style={-{Stealth[length=1.7mm]},semithick,draw=ink!80},
  ret/.style={-{Stealth[length=1.7mm]},semithick,dashed,draw=sea,rounded corners=3pt}]
\node[box,fill=ink!8] (a) at (11,0) {\textbf{Creators and agents}\\story, assets, edits};
\node[box,fill=ink!8] (b) at (37,0) {\textbf{Beat script}\\actions, preconditions};
\node[box,fill=teal!13] (c) at (63,0) {\textbf{Work}\\assembly, actions, tracks};
\node[box,fill=teal!13] (d) at (89,0) {\textbf{Program}\\binding, scheduling, evaluation};
\node[box,fill=teal!13] (e) at (89,-2.35) {\textbf{Snapshot}\\pose, artwork, draw order};
\node[box,fill=orange!16] (f) at (54,-1.68) {\textbf{Spatial projection}\\grasp, support, occlusion};
\node[box,fill=orange!16] (g) at (54,-3.04) {\textbf{Canvas rendering}\\pixels, final film};
\node[box,fill=ink!8] (i) at (11,-2.35) {\textbf{Review and revise}\\locate action, moment};
\draw[link](a)--(b);\draw[link](b)--(c);\draw[link](c)--(d);
\draw[link] (d)--node[right,font=\footnotesize]{time $t,\sigma$}(e);
\draw[link,rounded corners=3pt](e.west)--(72,-2.35)|-(f.east);
\draw[link,rounded corners=3pt](e.west)--(72,-2.35)|-(g.east);
\draw[link,rounded corners=3pt](f.west)--(32,-1.68)|-([yshift=2.8mm]i.east);
\draw[link,rounded corners=3pt](g.west)--(32,-3.04)|-([yshift=-2.8mm]i.east);
\draw[ret](i.north)--(a.south);
\draw[ret](a.north)--(11,1.03)--node[fill=white,inner sep=2pt,font=\footnotesize,text=sea]{edit existing work directly}(63,1.03)--(c.north);
\end{tikzpicture}
\caption{Solid arrows trace compilation, evaluation, and inspection. Dashed arrows show how authors revise the script or edit the work directly. Both observation paths start at the final snapshot.}
\label{fig:loop}
\end{figure}

Story development, language interpretation, and tool selection belong to the external agent. The engine supplies assets, actions, and constraints. Authors can enter through a beat script or directly edit an existing work (Figure~\ref{fig:loop}).

The compiler first lays out furniture and character activity areas. It then tracks presence, facing, posture, and hand occupancy in story order and inserts necessary preparations. Next, it schedules beats, pauses, subtitles, and transitions. The resulting work comes with a beat-to-time map, a record of insertions, and spatial diagnostics.

For example, if a character sits while carrying a silver ingot, the compiler can leave the right hand free to pull the chair. If the author assigned the ingot to that hand, the compiler must schedule a temporary release and recovery or report the conflict. Moving the palm cannot resolve competing uses of the same hand.

The distinction between a script and a work matters once an author edits the result. The script records the story decisions that led to the initial performance. The work also records tracks added directly by an animator or an agent. Reopening the work preserves those tracks. Recompiling the script alone can omit them, as in the boxing sequence in Section~\ref{sec:edit}.

\subsection{One Snapshot for Rendering and Spatial Queries}
At time $t$, $\sigma=-$ selects the state just before an event takes effect and $\sigma=+$ the state at which it takes effect. The spatial projection $\Pi$ and renderer $R$ produce the spatial state $X_{t,\sigma}$ and image $I_{t,\sigma}$ from one snapshot $S_{t,\sigma}$. The internal projection $X_{t,\sigma}$ includes the event side; the external interface is narrower, with \api{querySpace} querying by time and \api{inspectFrameState} selecting the event side, so $X_{t,\sigma}$ is not the return value of \api{querySpace} for arbitrary $\sigma$.
\begin{equation}
 W \xrightarrow{\ \mathrm{compile}\ } P,\qquad
 S_{t,\sigma}=P(t,\sigma),\qquad
 (X_{t,\sigma},I_{t,\sigma})=(\Pi(S_{t,\sigma}),R(S_{t,\sigma})).
 \label{eq:state}
\end{equation}

The selected sleeve, solved wrist transform, and cup owner are fixed before either read. A seek reconstructs the state at the requested work time. Inertial effects sample only the continuous interval in which their carrier was active, so previous preview positions cannot influence the result.

\subsection{Transform, Contact, and Draw Order}
When a character holds a cup, fingers inherit the palm's transform, the palm must align with the handle, and the cup may cover the palm while the fingertips cover the cup. Keeping transform inheritance, contact constraints, and draw order separate lets a cup change hands while its stage position stays continuous.

In the interaction extension, instance identifiers and named ports distinguish hands on different characters. Events map from local clocks to work time. The receiver first reaches its assigned anchor, then takes over the primary grip. Both characters reference one cup object, which is drawn once. A camera cut at the transfer changes where the cup appears on screen. The relevant continuity condition concerns its position and orientation on the stage. We evaluate this extension separately from the earlier shorts.

\subsection{Program and Agent Access}
The host exposes structured operations to the studio, scripts, and agents (Table~\ref{tab:host}). A caller can inspect the available parts, compile a rough cut, and locate a problem by time or beat. Frame evaluation requires no language model.

Suppose a director wants a character to display a token. An agent can use \api{inspectBeat} to find the display interval and \api{inspectFrameState} to identify the holding hand at its midpoint. If the grip is correct but the token is difficult to see, the next question concerns the selected artwork and the layers in front of it. Section~\ref{sec:space} illustrates how to interpret the returned state alongside the image.

\begin{table}[!htb]
\centering\small
\caption{Selected \texttt{EngineHost} operations. Callers can query a beat, instant, or edit independently.}
\label{tab:host}
\renewcommand{\arraystretch}{1.15}
\begin{tabular}{@{}>{\raggedright\arraybackslash}p{.23\linewidth}>{\raggedright\arraybackslash}p{.34\linewidth}>{\raggedright\arraybackslash}p{.36\linewidth}@{}}
\toprule
Question & Entry point & Result \\
\midrule
Available controls? & \texttt{discover} & Available actions, endpoints, assets, and parameters \\
Beat in conflict? & \texttt{compileScript}, \texttt{inspectBeat} & Beat time window, inserted actions, conflict location \\
State at time $t$? & \texttt{querySpace} (by time), \texttt{inspectFrameState} (event side) & Pose, object ownership, contact, and occlusion \\
Effect of an edit? & \texttt{auditRefinement} & Effective interval and affected parts \\
Declared intent met? & \texttt{auditPerformance} & Checked clips and detected deviations \\
\bottomrule
\end{tabular}
\end{table}

\subsection{Application Scope}
Table~\ref{tab:evidence-levels} separates complete productions from controlled tests of individual capabilities. A finished film tests whether the system can sustain a sequence of actions and revisions; a fixed-position handoff isolates the transfer of control between instances. Neither setting measures how quickly a running application can respond to new input.

\begin{table}[!htb]
\centering\small
\caption{Evidence by application. The last three rows identify potential uses and the evaluations they still require.}
\label{tab:evidence-levels}
\renewcommand{\arraystretch}{1.15}
\begin{tabular}{@{}>{\raggedright\arraybackslash}p{.20\linewidth}>{\raggedright\arraybackslash}p{.34\linewidth}>{\raggedright\arraybackslash}p{.36\linewidth}@{}}
\toprule
Application & Reusable capabilities & Evidence or open test \\
\midrule
2D motion comics & Story beats, actions and expressions, contact and occlusion checks & 11 shorts and a paired revision \\
Non-humanoid characters & Custom assembly, local editing, reuse across proportions & Five-stage jellyfish assembly, two- and three-footed objects \\
Multi-instance interaction & Shared objects, ownership transfer, stage relations across cuts & Fixed-position handoffs, including a gripper \\
2D games & Part hit testing, contact, object ownership, action reuse & Test live input and frame budgets \\
Interactive narrative and virtual characters & Branching reactions, gaze, expressions, and object interaction & Test response to users in real time \\
Educational animation & Part motion, process decomposition, spatial relation queries & Evaluate in teaching settings \\
\bottomrule
\end{tabular}
\end{table}

\section{Modular Character Assembly and Hierarchical Motion Control}\label{sec:drive}
Artwork determines appearance, the skeleton and assembly determine what can move, actions specify motion goals, and transitions connect successive actions. An artist can replace a profile drawing while an animator edits a wrist trajectory. The binding between the two determines whether the revised drawing still supports the action. Authors can therefore choose how much detail a shot needs. A distant runner may need only a hand silhouette. A close-up of a finger press requires independent control of the digit, without restaging the whole run.

\subsection{Selecting Artwork Across Views}
Each sprite has local coordinates, anchors, and variants. A binding table maps artwork slots to skeletal ports. On a sleeve, shoulder and wrist anchors determine placement while the cuff contour determines which region the sleeve occupies. For PNG assets, the engine extracts closed contours from the alpha mask and simplifies each loop separately to preserve holes and disjoint regions. Assembly checks for cycles, missing anchors, and seam errors.

Facing, pose, gesture, and expression select the drawing. A turn can replace the face. Within one view, an open palm and a fist may also require distinct drawings. If one drawing suffices, the engine can translate, rotate, or deform it. For discrete view and flexion changes, the compiler precomputes a selection table with hysteresis at 10\,ms intervals. Seeking and sequential playback therefore follow one selection history. Authors can preview flagged approximations and resolve or explicitly accept eligible gaps before delivery. Missing required structure and unreachable contacts remain errors.

\begin{figure}[!htb]
\centering
\includegraphics[width=.94\linewidth,viewport=22 510 1544 883,clip]{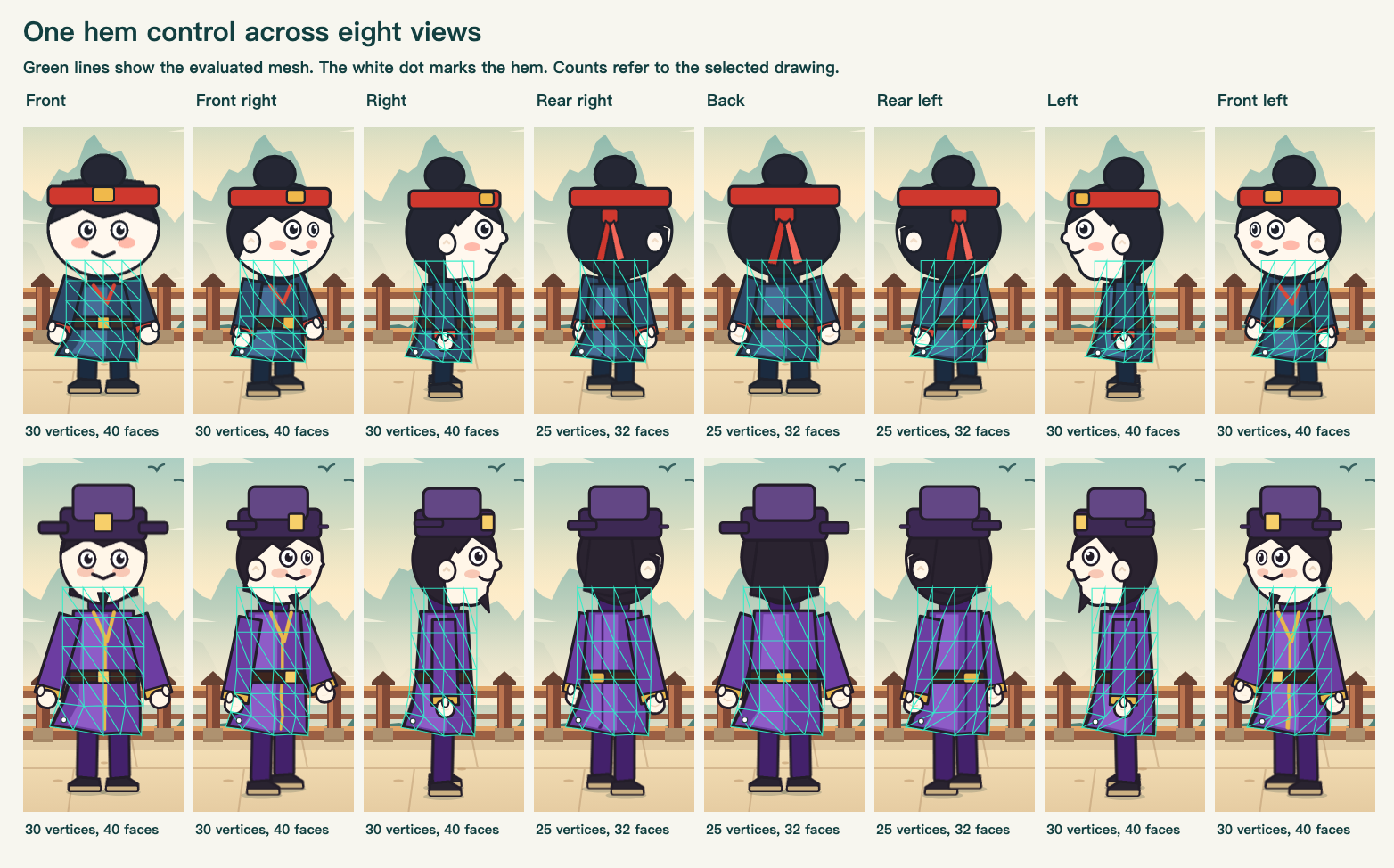}\\[-1pt]
\includegraphics[width=.94\linewidth,viewport=22 63 1544 459,clip]{figures/views.png}
\caption{One hem control on two characters across eight views, from front through right, back, and left to front-left. Green lines show the evaluated mesh. The front hem has 30 vertices and 40 triangles, the back and rear-oblique hems 25 vertices and 32 triangles.}
\label{fig:views}
\end{figure}

\subsection{Retargeting Across Compatible Assemblies}
A wrist port can carry a simple palm or a hand with independently articulated digits. Parts may themselves host parts and expose actions. An action that flexes one finger requires an assembly with that capability; a matching silhouette is not enough.

For relative motion, let $\ell_0$ and $\ell$ be the reference and target segment lengths at a port. The engine rescales local displacement as $\Delta p=(\ell/\ell_0)\Delta p_0$, using the appropriate length for the upper arm, forearm, or whole arm. Angles, stage targets, and locked foot placements retain their original meaning. Recasting allows the engine to recompute steps and contacts. A temporary hand replacement during an action must respect the lengths and anchors already in use.

For instance, doubling the length of a forearm doubles a relative offset expressed in units of that forearm. Scaling the cup's stage coordinates by that factor would move it across the table. The solver instead has to find a new arm pose that reaches the existing handle.

Drinking tea illustrates how several such targets interact. The head pose and selected mouth drawing locate the mouth anchor. The rim-to-mouth relation sets the cup pose, the handle constrains the palm, and the solver positions the arm within its reach limits. When the head turns, the entire chain must update. Following the old wrist path could preserve a perfect grip while pulling the rim away from the lips.

\subsection{Anchoring a Local Edit to a Step}
\begin{figure}[!htb]
\centering
\includegraphics[width=\linewidth,viewport=184 751 1402 1088,clip]{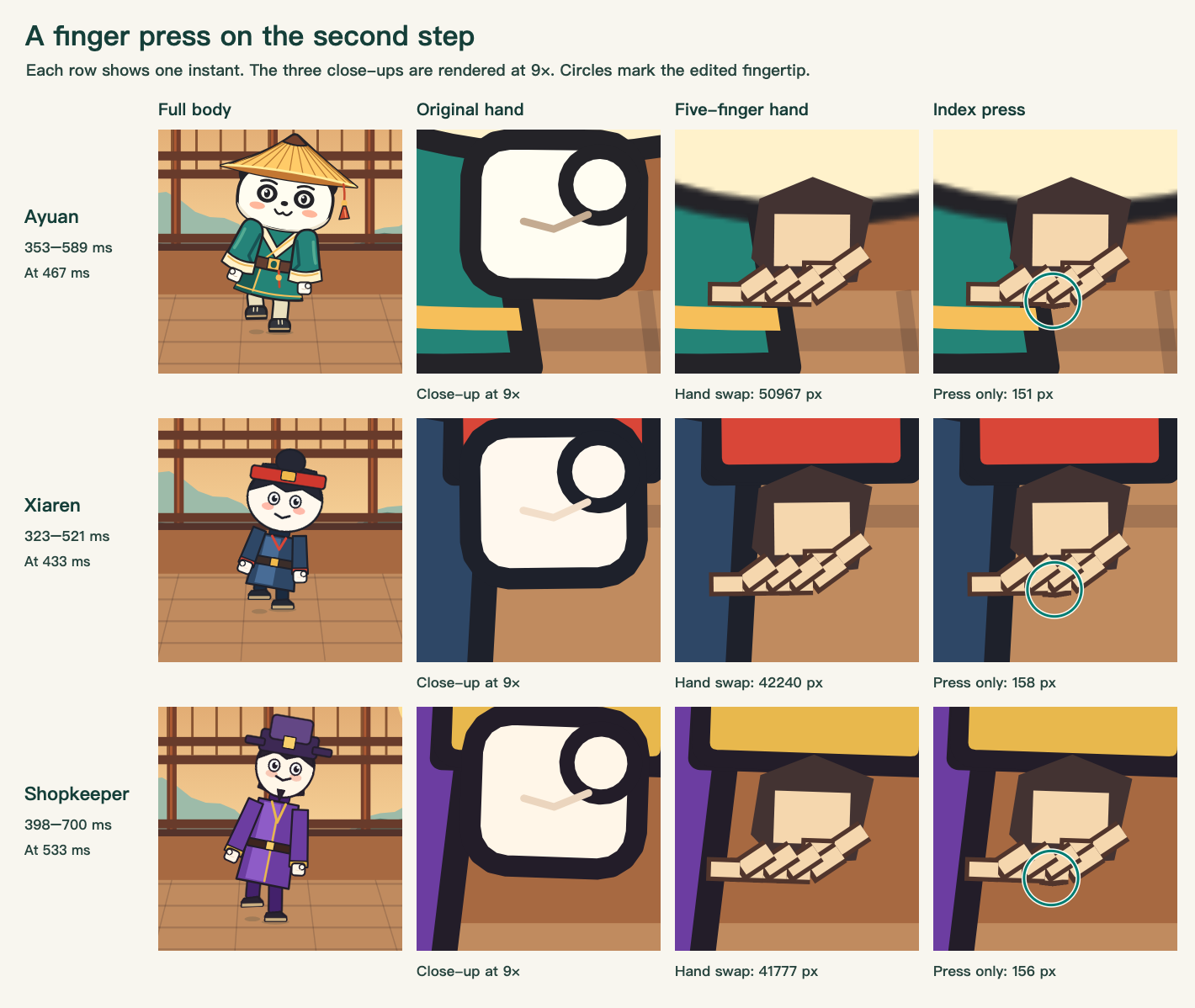}
\caption{Ayuan at 467\,ms. From left to right, the run, original hand, installed five-finger hand, and finger press. The three close-ups are rendered at $9\times$. Within the circle, 151 close-up pixels differ between the same hand with and without the press.}
\label{fig:stride}
\end{figure}

An author can stage a run before deciding how a hand should move. The following complete script mounts a five-finger hand and adds a light press of the left index finger on step two. Only the title has been translated. Removing \api{refinements} yields the baseline with the same hand installed (Figure~\ref{fig:stride}).

\newsavebox{\scriptbox}
\begin{lrbox}{\scriptbox}\begin{minipage}{.94\linewidth}
\small
\begin{verbatim}
{
  "format":"sand/solo-script-1", "title":"Step two",
  "scene":"inn", "actor":"yuan@1",
  "initial":{"at":"center","facing":"front"},
  "beats":[{"id":"go","kind":"move","to":{"dx":0,"dy":76},
    "durationMs":1400,"perform":{"target":"body","action":"run"}}],
  "human":{"format":"sand/human-1","ref":"human@2/person",
    "replace":{"leftArm.hand":"hands@2/fingerHand"}},
  "refinements":[{"id":"tap","beatId":"go","target":"leftPalm.index",
    "action":"pressBeat","args":{"amount":0.7},
    "window":{"kind":"step","step":2}}]
}
\end{verbatim}
\end{minipage}\end{lrbox}
\begin{center}
\fcolorbox{ink!15}{ink!3}{\usebox{\scriptbox}}
\end{center}

The script makes three choices independently. The beat \api{go} moves the body over 1,400\,ms. The replacement at \api{leftArm.hand} supplies the articulated hand. The refinement \api{tap} addresses \api{leftPalm.index} and refers back to the beat by identifier. Only the run has an absolute duration. The engine resolves step two from the gait plan and maps the press curve to that interval. When the press ends, the underlying action resumes at its current phase. Inserting dialogue or recasting can move the interval. If a shorter run has no second step, the engine reports an unresolved edit.

\subsection{Mesh Deformation, Skinning, and Secondary Motion}
One control can address different vertices on the front and back of a garment (Figure~\ref{fig:views}). Each view binds the control to its own mesh; vertex counts and numbering need not match across views.

Key shapes supply sparse vertex offsets. Free-form deformation (FFD) maps control-cage motion to enclosed vertices with a two-dimensional Bernstein basis~\cite{sederberg1986ffd}. Skinning blends bone transforms relative to rest using per-vertex weights. Secondary motion follows the recent motion of a parent part. History ends at a replacement, mirror change, or interruption of the parent, preventing inertia from leaking into the next assembly.

For a seam anchor with barycentric coordinates $\lambda_1,\lambda_2,\lambda_3$ inside a triangle, let $v_1,v_2,v_3$ denote evaluated vertices and $a$ the target position. We impose
\begin{equation}
  \lambda_1 v_1+\lambda_2 v_2+\lambda_3 v_3=a,
  \qquad \lambda_1+\lambda_2+\lambda_3=1 .
  \label{eq:pin}
\end{equation}
This pins the anchor while allowing the surrounding surface to bend. Two valid control curves can jointly invert a triangle. The compiler uses signed areas under combined controls to select times at risk, then evaluates the installed assembly and its deformation at those times before rejecting a motion.

\subsection{Building a Non-Humanoid Character}
In \textit{Tide Lantern}, a bead rises and falls as it crosses a bay. The author adds a bell, eyes, star tendrils, and two silk streamers. The streamers use one definition, with independent mounts and controls. A swimming action calls a paddle stroke four times. Key shapes and a $4\times4$ cage animate the bell, two bones deform each streamer, and secondary motion drives the tendrils.

\begin{figure}[!htb]
\centering
\includegraphics[width=\linewidth]{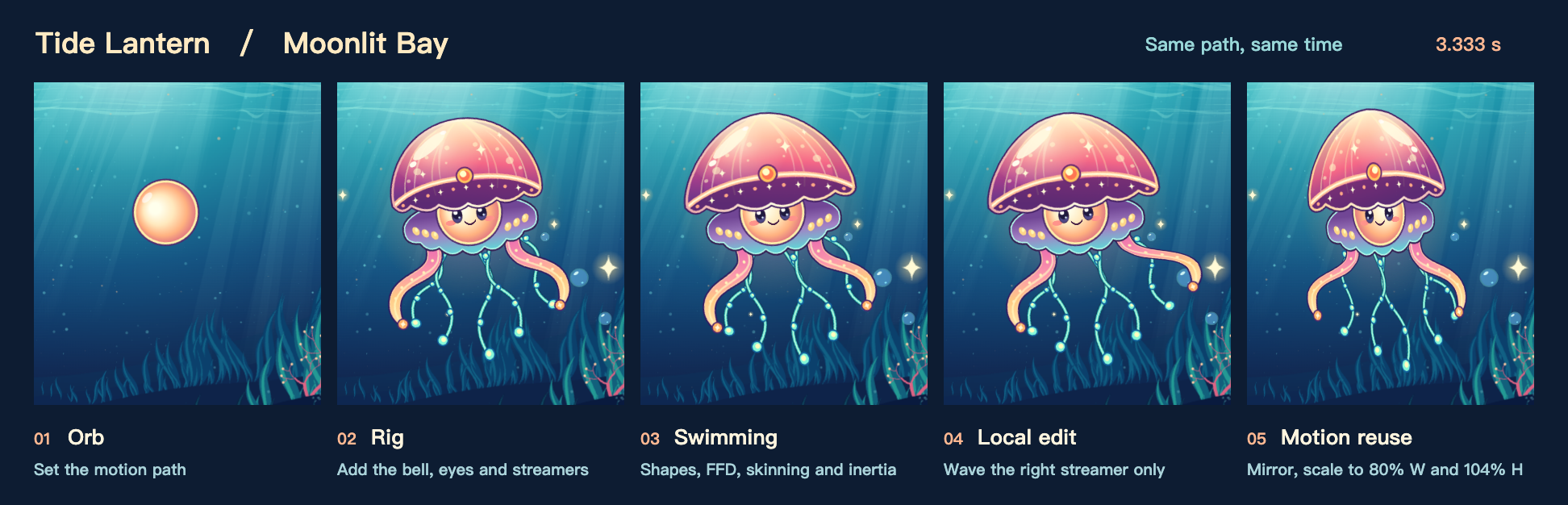}
\caption{\textit{Tide Lantern} at one instant across five playable stages. From left to right, a bead follows the route, gains parts, swims, waves one streamer, then mirrors and rescales horizontally to 80\% and vertically to 104\% with the same artwork, actions, tracks, and meshes.}
\label{fig:orb}
\end{figure}

Because both streamers use that definition, the author addresses the mounted instance to change just one side. Adding a wave on the right streamer from 2,760 to 4,000\,ms left the swimming action and route unaltered (Figure~\ref{fig:orb}, panels 3 and 4; Section~\ref{sec:evidence} gives the frame-by-frame comparison). As with the finger press, the author specifies a part and an interval within a larger performance.

\subsection{Continuity Across Actions}
Hand occupancy, supporting foot, and facing carry over between actions. Standing up transfers support from the seat to the feet. During a turn, the head, torso, and feet can change direction in sequence. An off-screen relocation lets a character leave on one side and re-enter on the other without traversing the visible stage. For periodic gestures, the local layer clock may differ from work time, as the guard revision in Section~\ref{sec:edit} illustrates.

\section{Synchronized Spatial Computation}\label{sec:space}
Consider a character displaying a token. A successful pickup establishes ownership. To determine whether the display works, the author also needs to know where the hand ended up, which layers cover the token, and whether the token contributes to the image. Table~\ref{tab:relations} distinguishes these observations.

\begin{table}[!htb]
\centering\small
\caption{Evidence for distinct spatial relations at a single instant.}
\label{tab:relations}
\renewcommand{\arraystretch}{1.15}
\begin{tabular}{@{}>{\raggedright\arraybackslash}p{.18\linewidth}>{\raggedright\arraybackslash}p{.36\linewidth}>{\raggedright\arraybackslash}p{.36\linewidth}@{}}
\toprule
Relation & Question answered & Primary evidence \\
\midrule
Transform inheritance & Where does a local point land on stage? & Final transform and attachment-point position \\
Contact constraint & Do the solved endpoints meet? & Post-solve residual and reachable range \\
Support relation & What supports the pose? & Support surface, sole contour, and transfer time \\
Object ownership & Which hand or surface holds the object? & Event-side state and primary-grip transfer \\
Draw order & Do overlaps follow the required order? & Comparison of the constraint order with the draw list \\
Visibility & Does the edit change the composite? & Part-only render, full-frame render, and foreground-removal intervention \\
\bottomrule
\end{tabular}
\end{table}

\subsection{Contact and Support}
Let $\bar a_o$ be a homogeneous grip point on prop $o$, $T_o$ its final $2\times3$ affine stage transform, and $p$ the endpoint of the installed palm or gripper. The grip residual $e_{op}$ measures alignment in stage units. The maximum component change $J_o$ measures continuity of the object's transform across a handoff.
\begin{equation}
 e_{op}(t,\sigma)=\bigl\|T_o(t,\sigma)\,\bar a_o-p(t,\sigma)\bigr\|_2,\qquad
 J_o(t)=\max_{i,j}|(T_o(t,+)-T_o(t,-))_{ij}|.
 \label{eq:contact}
\end{equation}

We reconstruct $p$ from the solved joint or socket. Substituting the requested target could yield zero residual even for an arm too short to reach. At handoff, we check both endpoints in stage coordinates before applying the camera transform. Because $J_o$ compares both linear and translation terms, it has no interpretation as a pixel distance.

\paragraph{A change in ownership at fixed geometry.}
In the pickup at $10{,}564$\,ms, the right hand stays at $(596,332)$, the cup bounds remain $(600,317)$--$(640,343.5)$, and its geometrically visible fraction remains $83.6\%$. At $\sigma=-$ the table supports the cup and the hand is free. At $\sigma=+$ the right hand holds it. Sampling by timestamp alone would conflate these states.

\paragraph{Deformable soles.}
Footplant constraints address sliding during stance~\cite{kovar2002foot}. A 2D sole can also sink between stable anchors. Let the support coordinate increase downward along the normal. For ground depth $G$ and original and deformed depths $b(q)$ and $c(q)$ of a source point $q$, we measure additional penetration as
\begin{equation}
 d(q)=\max\bigl(0,\ c(q)-\max(G,b(q))\bigr).
 \label{eq:floor}
\end{equation}
The pointwise bound prevents an existing overlap at one point from allowing the rest of the shoe to sink. We test contour endpoints, crossings with mesh edges, and crossings of the undeformed contour with the floor. The solver adjusts normal displacement within the degrees of freedom left by fixed anchors, preserving tangential motion and swing clearance.

\subsection{Draw Order and Occlusion}
Layer order can vary across overlap regions~\cite{mccann2009local}. A palm may lie behind a cup while the fingertips curve in front of it. To detect inversions, we derive the required order from validated grips, attachment relations, and local depth constraints. We compare that order with the actual draw list. Using the draw list itself to infer the intended order would make a misplaced sleeve look correct by construction. When the available constraints leave the order open, the overlap goes to review.

\paragraph{Two props at the same timestamp.}
In the fourth-round short \textit{Proof of Lying Flat}, a character lies down holding a token in the right hand and a scroll in the left. We inspected the saved work and a fresh compilation of its source script at the time flagged in the original report. Both agree on ownership, yet the grip positions and the token's visible fraction differ (Table~\ref{tab:frame}).

\begin{table}[!htb]
\centering\small
\caption{\textit{Proof of Lying Flat} at 19,400\,ms ($\sigma=+$) in one engine version. Grip points are in stage coordinates. Visible fractions are the geometric estimates returned by \api{exposedRatio}.}
\label{tab:frame}
\renewcommand{\arraystretch}{1.15}
\begin{tabular}{@{}lrr@{}}
\toprule
Observation & Reloaded saved project & Recompiled from script \\
\midrule
Project duration (ms) & 46,754 & 46,094 \\
Pose & Supine & Supine \\
Right-hand grip point & $(223.213,356.785)$ & $(226.343,348.120)$ \\
Left-hand grip point & $(298.925,373.956)$ & $(292.493,368.403)$ \\
Visible fraction of token & 0.000 & 0.059 \\
Visible fraction of scroll & 0.943 & 0.943 \\
Clips checked / issues reported & 15 / 0 & 15 / 0 \\
\bottomrule
\end{tabular}
\end{table}

Both snapshots place the head, mouth, and right fingers in front of the token. The value 0.000 in the first column is a geometric estimate at the precision of the interface. Whether removing the token would change any pixels is a separate question. The zero-issue reports from \api{auditPerformance} cover only declared, computable conditions. Recompilation also changed the duration, so the two samples may represent different action phases. Comparing versions requires the action identifier as well as the timecode. This comparison alone cannot establish an improvement in the solver.

\subsection{Distinguishing Ineffective Controls from Hidden Motion}
If a hem appears still under a wind control, the selected drawing may lack a binding, pins may cancel the displacement, or a foreground layer may hide moving cloth. We use two interventions to distinguish these outcomes.

\paragraph{Remove one track contribution.}
Let $A_t$ be the selected target drawings at time $t$, $V_a$ the vertices of drawing $a$, and $v_{ai}$ their solved local positions. Remove only track $k$'s current write, then replay the remaining overrides and additions in order from the drawing's defaults. Recompute the local mesh with unchanged bones, supports, attachment constraints, and inertial history. Denote the resulting positions by $v^{(-k)}_{ai}$. For a nonempty target set and two valid evaluations, define
\begin{equation}
  D_k(t)=\max_{a\in A_t}\max_{i\in V_a}
       \left\|v_{ai}(t)-v^{(-k)}_{ai}(t)\right\|_2 .
  \label{eq:edit}
\end{equation}

Both meshes come from one drawing, so no cross-view correspondence is needed. Zeroing the combined channel would also remove other tracks. Holding history fixed isolates the contribution at the current sample. Replaying the whole clip without track $k$ would answer a different question, since it could also change the motion inherited from earlier samples.

A window is effective if a nonzero request produces $D_k(t)>0$ at any output sample. Structurally inert controls and fully pinned targets count as ineffective windows and remain in the denominator. The report preserves ineffective subintervals and distinguishes zero input, intentional hiding, missing targets, and invalid comparisons. For example, removing a compensating track can invert a triangle, leaving no valid distance to report.

\paragraph{Isolate the change in the image.}
Given 8-bit RGBA images $I$ and $J$ on the same pixel grid $\Omega$ with identical framing, count changed pixels as
\begin{equation}
  N_\tau(I,J)=\sum_{x\in\Omega}
  \mathbf{1}\!\left[\max_{c\in\{R,G,B,A\}}|I_c(x)-J_c(x)|>\tau\right].
  \label{eq:pixels}
\end{equation}

For each control toggle, compare the isolated part, the full composite, and the composite with the part omitted. A residual difference after omission prevents attributing the entire change to the target. If the isolated part changes but the composite does not, remove foreground layers drawn after the target from both renders. If this reveals the difference, restore layers one at a time, keeping a layer out whenever its return suppresses the difference. The remaining removal set is sufficient but may be nonunique. Failure to recover a difference leaves the cause unresolved.

\begin{figure}[!htb]
\centering
\includegraphics[width=.92\linewidth,viewport=210 1029 1138 1209,clip]{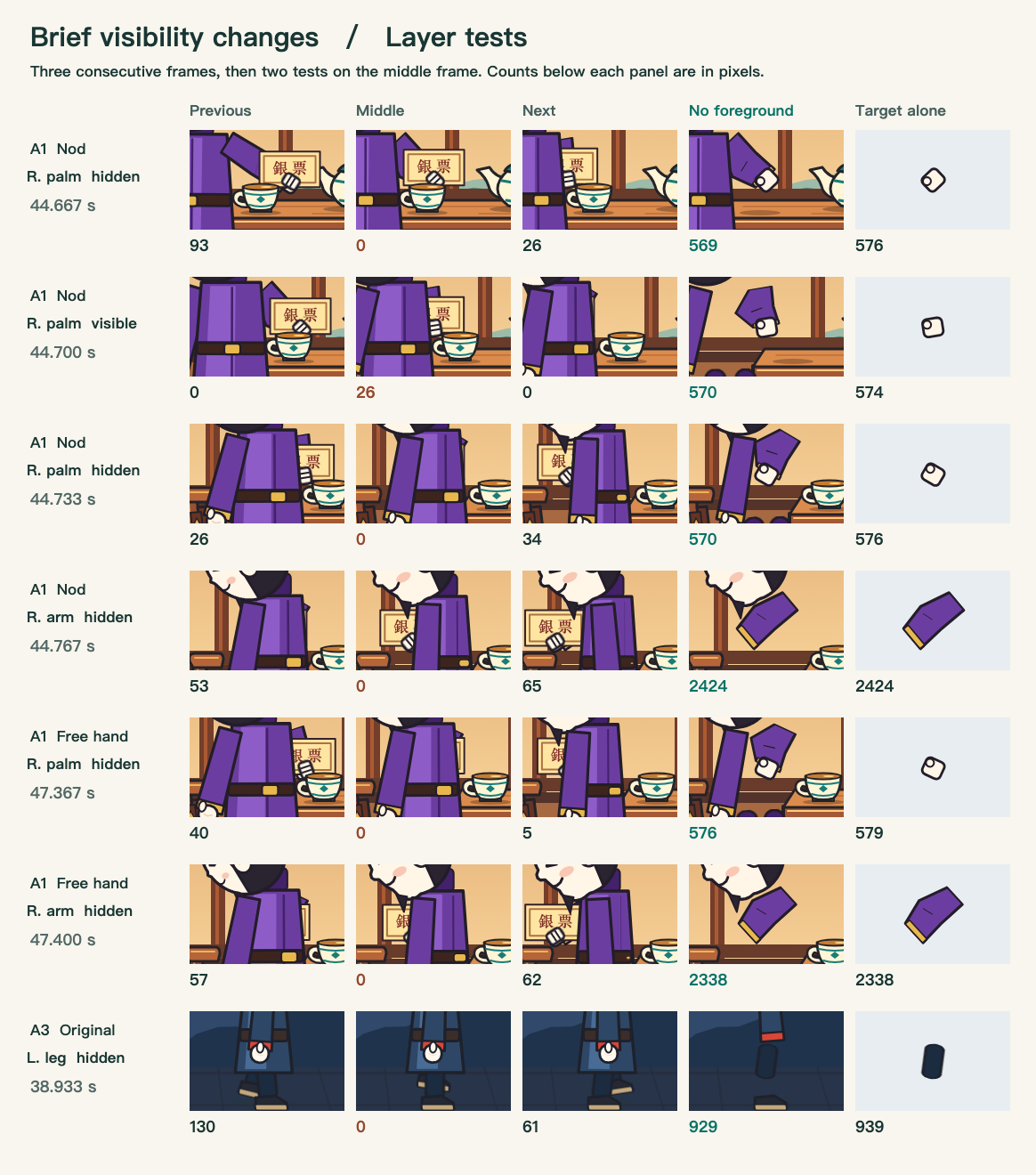}\\[1pt]
\includegraphics[width=.92\linewidth,viewport=210 534 1138 679,clip]{figures/windows.png}
\caption{Right palm at 44,667\,ms (top) and right arm at 44,767\,ms (bottom). The first three columns show successive frames. The last two show the middle frame without foreground and the target alone. The palm contributes zero pixels in the middle frame, 569 after removal, and occupies 576 in isolation.}
\label{fig:recovery}
\end{figure}

To measure a part's contribution at a single instant, we instead toggle its draw command within that frame. For a brief disappearance we inspect the isolated middle frame, neighboring motion, and actual order (Figure~\ref{fig:recovery}).

\subsection{Local Checks and Full Replay}
During editing, an agent may try several values for a single key at the corner of the mouth. The deformation precheck resolves the full sampling plan for each candidate. It then considers both the old and new track windows and the changes to the assembly. If a key moves later in time, checking only the destination can miss a change where the old key used to be.

A cached check can be reused only outside the affected region and only if it passed for the same program version, timestamp, and event side. Changes to grip or support can extend the region into later actions. Local checks screen candidates; final verification rebuilds the observation history over the entire film.

\section{Evaluation}\label{sec:evidence}
We test reuse after assembly changes, diagnosis of invisible edits, and failures in complete agent-authored films. Intervention results are reported separately from observations made during production.

\subsection{Experimental Setup}
Controlled tests vary the character, view, binding, or deformation while holding other inputs fixed. Version comparisons replay saved works or recompile source scripts. The handoff trials use a fixed-position extension of the unified work model. The production archive spans four authoring rounds under evolving checks. Appendix~\ref{app:records} summarizes the materials, sampling, and measurement protocol.

\subsection{Non-Humanoid Assembly}
In \textit{Tide Lantern}, the swimming and waving versions differ in 37 of 192 frames, all within the wave interval. Omitting the right streamer from both renders eliminates the differences in all 37 frames. The other 155 frames match pixel for pixel. The edit changed the specified part and left the underlying swim intact. At frame 100 the wave moves the glowing bead on the right streamer horizontally by $+35.23$ stage units. After mirroring and rescaling, the displacement is $-33.64$.

The wave comparison tests the combined result of all layers. It cannot by itself establish whether the individual deformation controls contribute to the swimming version. With assembly and choreography fixed, we disabled one effect and compared the result with the full render at the same instant (Table~\ref{tab:deform}). For the bell, this separates the contribution of the shape offsets from that of the cage. For a streamer, disabling each set of bone weights in turn tests whether both segments influence the drawing. All five interventions changed the image, including the one that removed only the tendrils' response to earlier motion.

\begin{table}[!htb]
\centering\small
\caption{Changes to the swimming jellyfish when disabling individual effects ($\tau=0$). Sample times differ across rows, so counts establish an effect but do not rank its importance.}
\label{tab:deform}
\begin{tabular}{@{}llrr@{}}
\toprule
Intervention target & Effect disabled alone & Sample point & Changed pixels \\
\midrule
Bell & Vertex offsets of key shapes & 500\,ms & 30,809 \\
Bell & Free-form deformation cage offsets & 1,000\,ms & 26,293 \\
Streamer & Proximal bone weights & 730\,ms & 6,453 \\
Streamer & Distal bone weights & 1,000\,ms & 10,201 \\
Star tendrils & Secondary-motion response & Frame 100 & 12,160 \\
\bottomrule
\end{tabular}
\end{table}

\subsection{Does a Finger Press Follow the Second Step?}
We changed only the character identifier in the script in Section~\ref{sec:drive}, compiled each variant with one engine version, and queried \api{tap} after saving and reloading. All five bindings resolved to the left index fingertip. The second step occupied $[353,589)$\,ms for the three vector characters, $[323,521)$\,ms for the sprite version of Xiaren, and $[398,700)$\,ms for the tall shopkeeper. From these boundaries, copying Ayuan's absolute interval would start the shopkeeper's press 45\,ms early and finish it 111\,ms early.

The binding test establishes when and where the press is scheduled. A separate canvas test asks how much of the image changes. We mounted the five-finger hand either just for step two or throughout the shot. Both installations produced identical images within the step. Outside that interval the two installations can show different hands. We therefore compared each installation with its own baseline, keeping the hand in place and removing only the press.

We sampled 52 frames per model. Of the 260 frames, 36 lay inside step two. Only the fingertip mesh moved relative to baseline in those frames, and 31 showed a composite difference ($N_2>0$ at $960\times540$). All 224 frames outside the step matched their baselines pixel for pixel. The overall skeleton, footfalls, props, and camera agreed throughout. The five remaining samples inside the step illustrate the distinction between a change in mesh coordinates and a change that exceeds the image threshold.

\subsection{View Selection and Local Control}
\begin{figure}[!htb]
\centering
\includegraphics[width=\linewidth,viewport=0 535 1480 1228,clip]{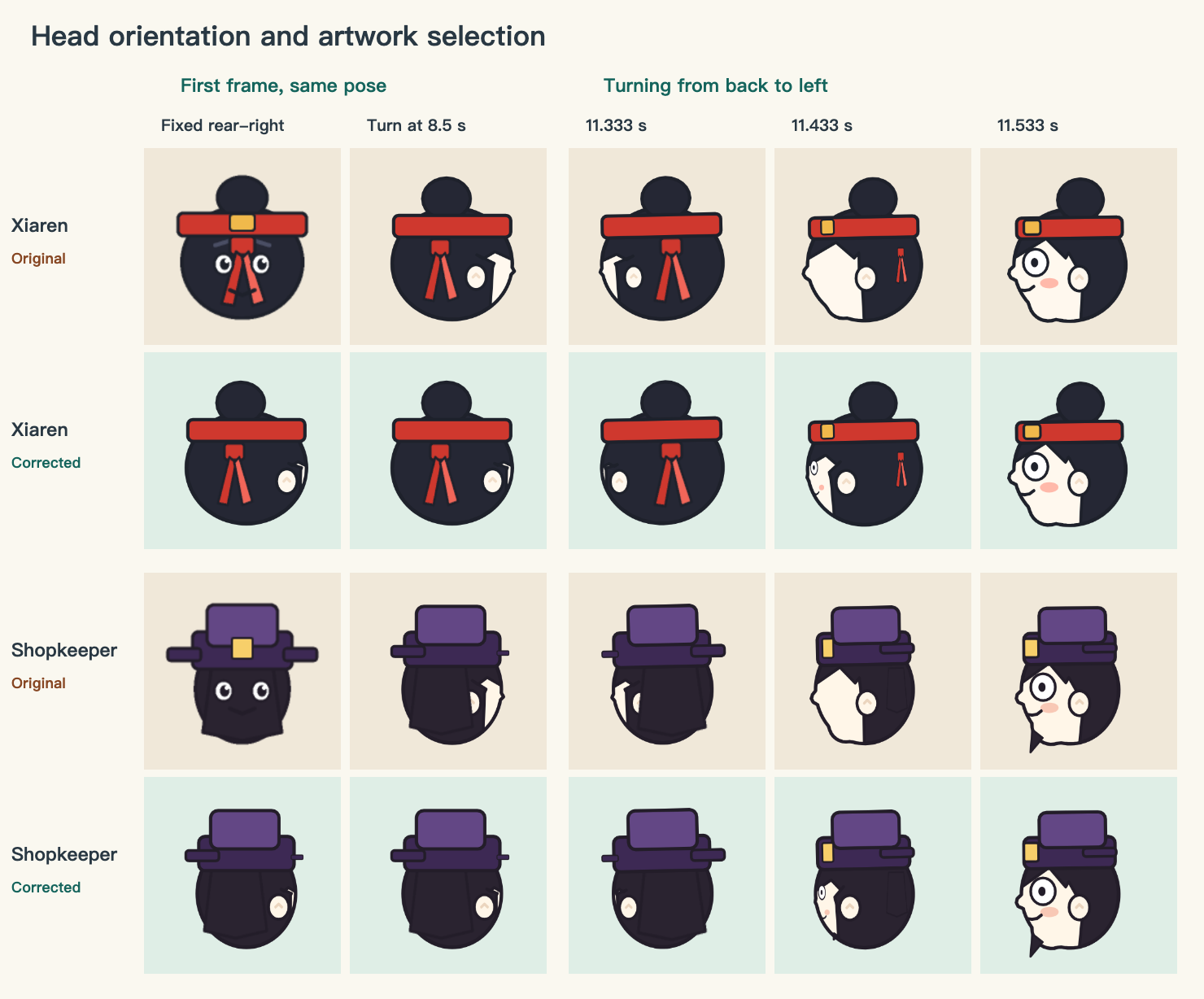}
\caption{Left pair, the first frame of two projects that differ only by a later turn. The old selector (top) changes the face, while the revised selector (bottom) preserves it. Right, three instants in a turn from back to profile. After correction the near eye is visible by 11.433\,s.}
\label{fig:turn}
\end{figure}

\paragraph{Can a later turn change an earlier view?}
An early selector chose the head drawing based on whether the entire work contained a turn. Adding a turn at 8.5 seconds could therefore alter the opening face. We switched to selection by current pose and compared fixed-view projects with copies containing the later turn. The early RGBA images matched in all 48 pairs across two characters, eight views, and three instants (Figure~\ref{fig:turn}).

\paragraph{Does a bound control move its target?}
We crossed two characters, eight orientations, and three hem bindings. We applied a constant nonzero request to three vertices and checked 31 output times over the 1,020\,ms window. One mapping covered the front view alone, one covered all views, and one pinned all three driven vertices. The original check cleared all 48 windows. Per-track evaluation retained the 18 with displacement and flagged the other 30 (Table~\ref{tab:effects}).

The two failure modes call for different edits. For the front-only mapping, 14 windows had no binding on the selected drawing. The artist can supply the missing bindings. In the pinned condition all 16 windows had bindings, but the constraints fixed every driven vertex. Here the artist must change the pins or choose a different region to animate. These deliberately constructed cases test the distinction between binding and motion. Their frequencies do not estimate the prevalence of ineffective edits in production.

\paragraph{Does the motion reach the composite?}
We activated 17 candidate controls individually for each character and view on a $960\times540$ canvas. We counted one case per character, view, and control. The resulting 272 cases are distinct from the 48 time windows in the preceding test. In 26 cases the selected view hid the target by design. All 246 remaining cases showed both vertex displacement and a change in the isolated drawing. Omitting the target removed the difference in every case. Yet 14 changes disappeared in the composite (Table~\ref{tab:visibility}).

\begin{table}[!htb]
\centering\small
\caption{A constant nonzero hem control under three bindings. The last two columns count windows cleared for delivery without an author override.}
\label{tab:effects}
\begin{tabular}{@{}lrrrr@{}}
\toprule
Mapping & Windows & Displaced & Original check & Per-track check \\
\midrule
Front only & 16 & 2 & 16 & 2 \\
All views & 16 & 16 & 16 & 16 \\
Three driven vertices pinned & 16 & 0 & 16 & 0 \\
\bottomrule
\end{tabular}
\par\medskip
\caption{Individual control toggles at $\tau=2$. The last two columns partition the cases with an isolated change. View-hidden targets are counted separately.}
\label{tab:visibility}
\begin{tabular}{@{}lrrrrr@{}}
\toprule
Character & Tested & View-hidden & Isolated change & Visible in scene & Occluded \\
\midrule
Xiaren & 136 & 13 & 123 & 113 & 10 \\
Shopkeeper & 136 & 13 & 123 & 119 & 4 \\
\midrule Total & 272 & 26 & 246 & 232 & 14 \\
\bottomrule
\end{tabular}
\end{table}

Removing foreground recovered differences of 142 to 1,416 pixels in all 14 cases. The head hid the rear hair in six, the torso hid the far arm in four, and the torso and near arm jointly hid the far palm in four. A hand passing behind the torso can be appropriate during a swing. That occlusion during a deliberate display may justify changing the shot.

\subsection{Contact, Support, and Draw Order}
\paragraph{An ordering error among ordinary occlusions.}
At about 11.2 seconds in \textit{The Last Line of the Composure Test}, the far sleeve abruptly merged with the near sleeve as the character reached for a cup. The palms had not exchanged sides. The first positive reach weight had moved the entire far arm in front of the torso. After deriving arm order from chest orientation and shoulder depth, frames 323--357 consistently drew the far sleeve, far palm, torso, and near sleeve in that order. The hand could still reach the handle.

With the three round-three works fixed, the baseline, revised spatial checks, and subsequent rendering and occlusion fixes yielded 74, 30, and 0 review items. Six of the intermediate 30 concerned landing or reclining. Of the 24 in the vector short, six reflected the ordering error and 18 were resolved by denser sampling and foreground removal. The decline reflects both changes to the image and stronger evidence for ordinary occlusion.

\paragraph{Replaying earlier scripts.}
One script requested a left-hand point while that hand held a scroll and the right held a cup. The compiler now rejects this conflict. We tested two alternatives, a nod that preserved both holds and a point with the scroll temporarily stowed. Including other historical inputs, seven successfully compiled projects produced 8,434 frames with seven brief visibility windows. We inspected 474 millisecond samples, counting overlapping windows separately (Figure~\ref{fig:recovery}). Reversing order, clearing the target, or deleting foreground invalidated the occlusion evidence in all 21 perturbations. In each perturbation we asked whether the earlier explanation still held. For example, a disappearance caused by clearing the target should no longer be attributed to a foreground layer. These cases test specific faults and give no general detection rate.

\paragraph{Sole clearance.}
At 10\% deformation amplitude, additional penetration in Eq.~\eqref{eq:floor} exceeded $10^{-7}$ in 54 of 218 swinging-foot samples from two characters and 61 of 313 from two- and three-footed circular assemblies. After correction, both counts fell to zero. We returned to the 115 positions that had failed and checked whether the correction had simply immobilized the soles. All retained deformation along the surface normal.

We then examined the rendered silhouette. At $6\times$ resolution, 14 samples still gained below-floor pixels. Changing only the sampler reproduced nine increases, and retaining tangential motion reproduced the other five. Pixel counts alone cannot establish downward motion.

\paragraph{Handoffs between independently controlled endpoints.}
The seven projects in Table~\ref{tab:transfer} span 672 output frames. The transfer at 1,517\,ms falls between samples at 30 frames/s. Comparing the neighboring frames would mix the transfer with ordinary motion and, in some cases, a camera cut. We therefore queried both event sides at the transfer time. The stage coordinates test the alignment of the two grips. The canvas tests whether the viewer still sees a single cup in the new shot. We recomputed 928 state probes from source anchors and final transforms and checked 886 positions on the browser canvas. Forward playback, reverse sampling with reordered declarations, and a seeded shuffle gave identical RGBA at corresponding positions. Every position had one cup draw command with a nonzero pixel contribution.

\begin{table}[htbp]
\centering\small
\caption{Fixed-stage handoffs, 96 frames per project. Both probe sets include event sides. State probes also include sub-millisecond times. The last column gives the minimum pixel change on cup omission ($\tau=0$).}
\label{tab:transfer}
\begin{tabular}{@{}lrrr@{}}
\toprule
Handoff setup & State probes & Canvas probes & Min. changed pixels \\
\midrule
Between left and right hands &126&120&422 \\
Between gripper ports &126&120&888 \\
Between hands with cut &130&124&971 \\
Two characters &136&130&524 \\
Two characters with cut &140&134&971 \\
Character to gripper with cut &134&128&917 \\
Two instances, same design &136&130&531 \\
\bottomrule
\end{tabular}
\end{table}

These checks establish that the prop remains present and that sampling order does not change its image. They leave open whether the arms move continuously. An earlier implementation kept the cup transform continuous at events, yet the giver's elbow jumped about 28 stage units over $170\to171$ and $1{,}787\to1{,}788$\,ms. A two-link chain can change elbow branches while preserving the grip. The revised approach and withdrawal interpolate joint angles from the current segments through extension when bend directions differ. Translation and rotation of the prop share a smooth time curve.

We added a millisecond regression check after observing the jumps. Across 22,400 adjacent intervals on these projects, peak displacements were 0.374 and 0.522 stage units for intermediate joints and endpoints, respectively. Maximum $J_o$ was zero at sampled events. Grip or support residuals were below $4.02\times10^{-13}$ and transfer residuals below $2.85\times10^{-13}$. The checks cover the sampled instants on the development cases. They provide no bound on motion between samples.

\subsection{Local Editing and Replay}
Within a session, we edited one mouth-corner key at four values for each of two characters, repeating twice and alternating the order of local and full prechecks. Each local check recomputed 30 of 681 checkpoints and reused 651. Median wall times across 16 pairs were 152.2\,ms locally and 1,493.7\,ms in full. One local check was slower. These timings cover only the deformation precheck for this edit. They exclude story development, rendering, and final verification.

We also replayed ten saved projects before and after the deformation revision. Per-frame digests of raw RGBA, draw order, and physical space agreed across all 9,040 frames per version. This test fixes the saved work. Table~\ref{tab:frame} instead compares it with a new compilation of the source script.

\subsection{Agent-Authored Motion Comics}
Agents received requirements such as a change from sitting on a chair to a floor pose, a two-handed display while reclining, a rightward exit, or a boxing sequence. They consulted the available assets and actions, devised stories, wrote scripts or edited public tracks, and exported the films. Reports distinguish hard constraint violations from cases requiring review.

\begin{table}[htbp]
\centering\small
\caption{Retained shorts by round. Flags are review items in the original render reports. Changes in the checks preclude comparing these counts as defect rates.}
\label{tab:agents}
\begin{tabular}{@{}lrrrl@{}}
\toprule
Round & Films & Frames & Flagged & Main coverage \\
\midrule
R1 & 2 & 1,248 & 12 & Display, sitting, drinking \\
R2 & 3 & 4,182 & 34 & Dual holds, hand switch, pickup \\
R3 & 3 & 4,512 & 30 & Floor poses, furniture, pickup by a vector character \\
R4 & 3 & 4,578 & 17 & Boxing, reclining display, two-hand actions \\
\bottomrule
\end{tabular}
\end{table}

One agent made the two first-round films in sequence. Each later round used three separate authoring contexts. In round three, an agent saw a summary of earlier reports before rendering. To preserve the isolation required in that round, we excluded its draft and assigned the task to another agent. The retained films had zero hard errors in their original reports, with review items as shown in Table~\ref{tab:agents}. Contexts could share a model and tools. The archive lacks a complete count of attempts for estimating first-pass success.

The 11 retained films contain 14,520 frames at 30 frames/s, or 484 seconds in all. We counted only the revised cut of the boxing sequence in that total. Both cuts enter the paired comparison below. This distinction lets us examine an editorial decision without counting two versions of the same story as separate productions.

\begin{figure}[!htb]
\centering
\includegraphics[width=.326\linewidth,viewport=160 480 730 879,clip]{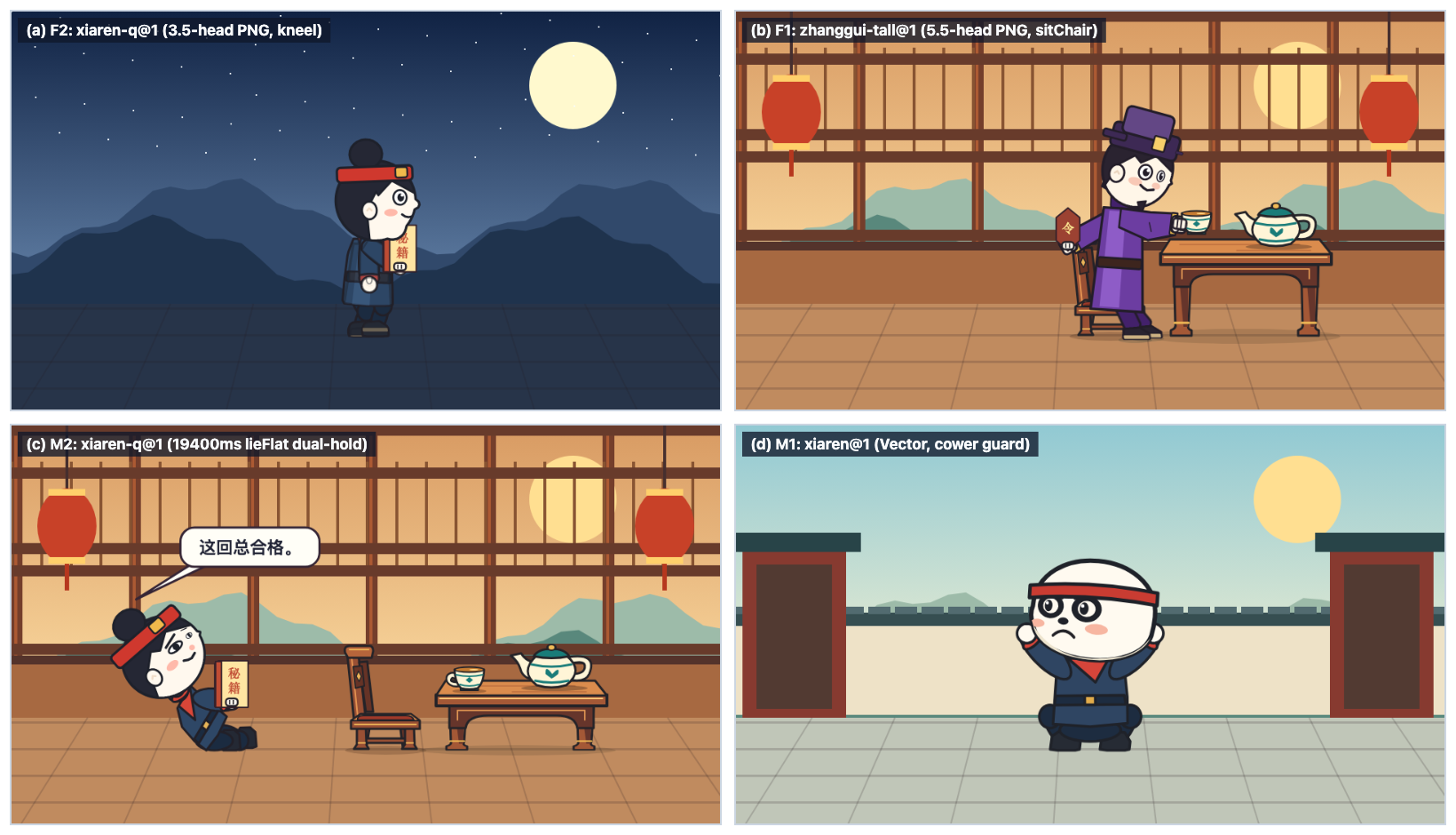}\hfill
\includegraphics[width=.326\linewidth,viewport=995 480 1565 879,clip]{fig2_showcase.png}\hfill
\includegraphics[width=.326\linewidth,viewport=19 5 931 643,clip]{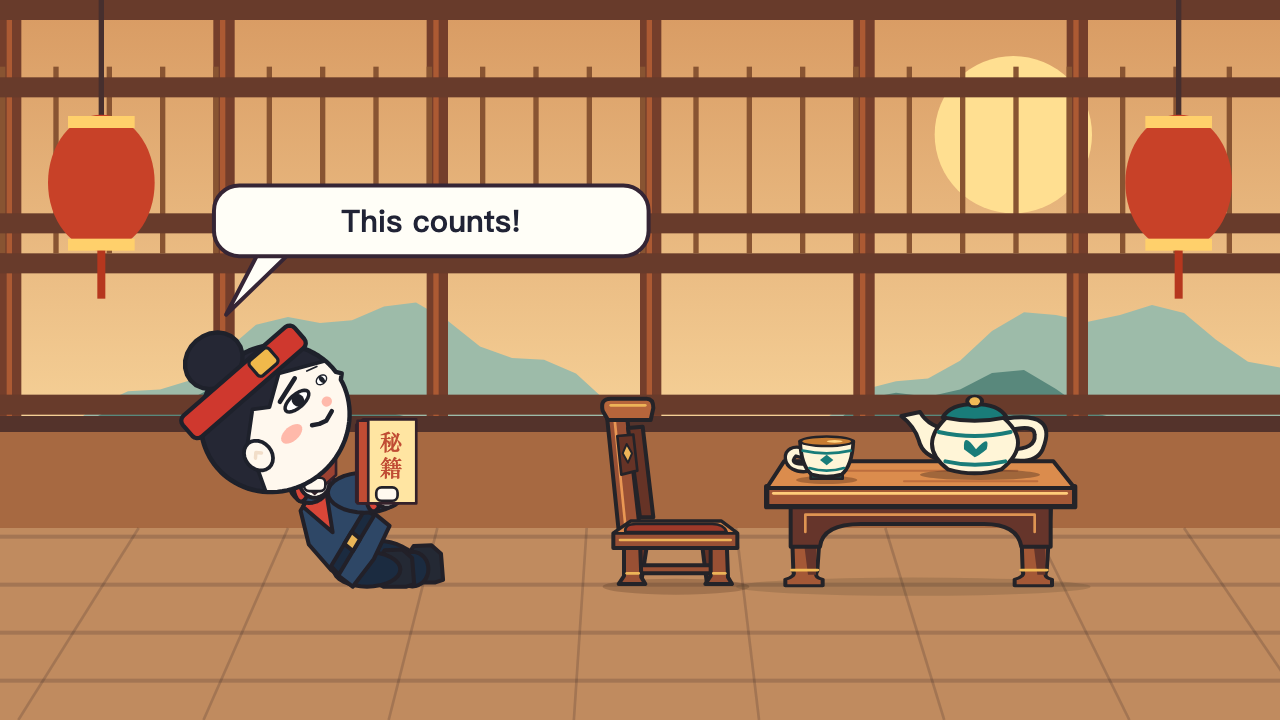}
\caption{Three agent-authored scenes. Left, a student tries kneeling to avoid falling. Center, a shopkeeper drinks in \textit{One Cup of Tea in Retirement}. Right, a clerk lying down with two props. In this figure and Figure~\ref{fig:story}, dialogue was translated for display with motion, timing, and camera unchanged. Measurements use the original renders.}
\label{fig:stories}
\end{figure}

Floor poses recur across different stories. In \textit{The Unfalling Master's Retake}, a student tries kneeling, sitting, and finally lying down to avoid falling, only to discover that the exam requires standing up immediately. In \textit{Proof of Lying Flat}, a clerk uses a scroll and seal to approve his own request for rest (Figure~\ref{fig:stories}).

\subsubsection{Revising a Boxing Sequence}\label{sec:edit}
\begin{figure}[!htb]
\centering
\includegraphics[width=.242\linewidth,viewport=290 44 990 720,clip]{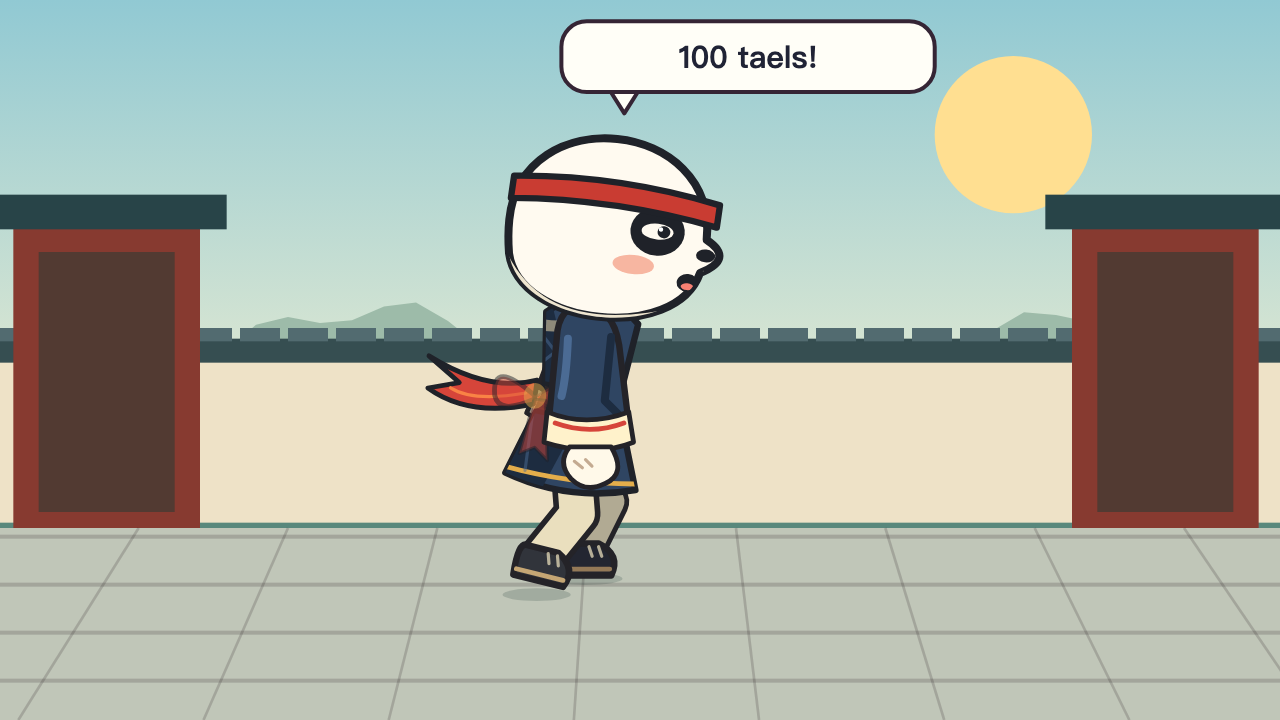}\hfill
\includegraphics[width=.242\linewidth,viewport=290 44 990 720,clip]{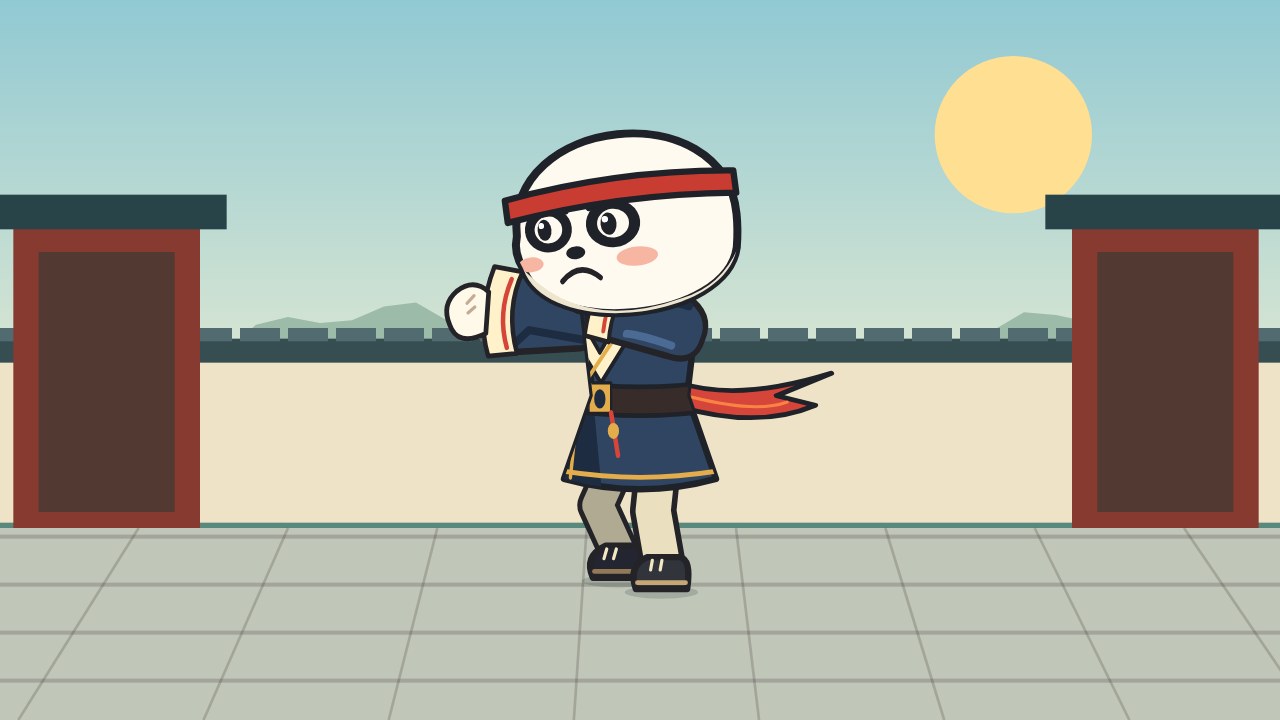}\hfill
\includegraphics[width=.242\linewidth,viewport=330 44 1030 720,clip]{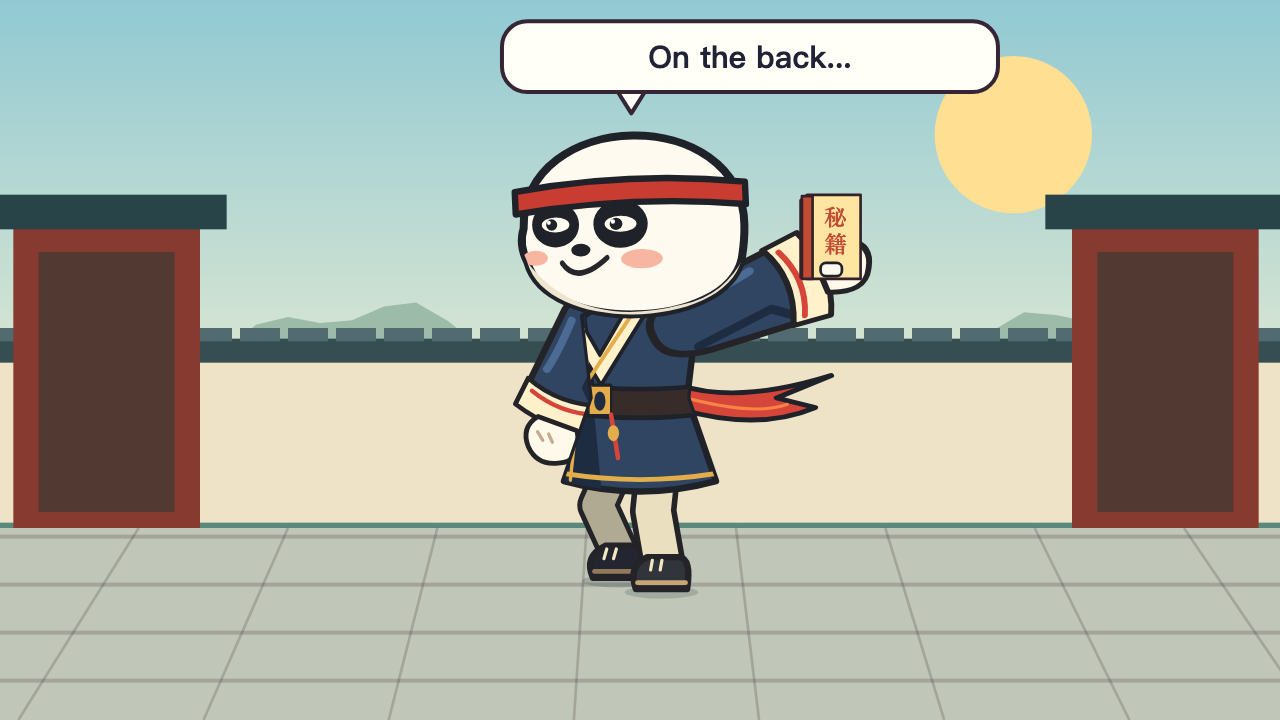}\hfill
\includegraphics[width=.242\linewidth,viewport=380 44 1080 720,clip]{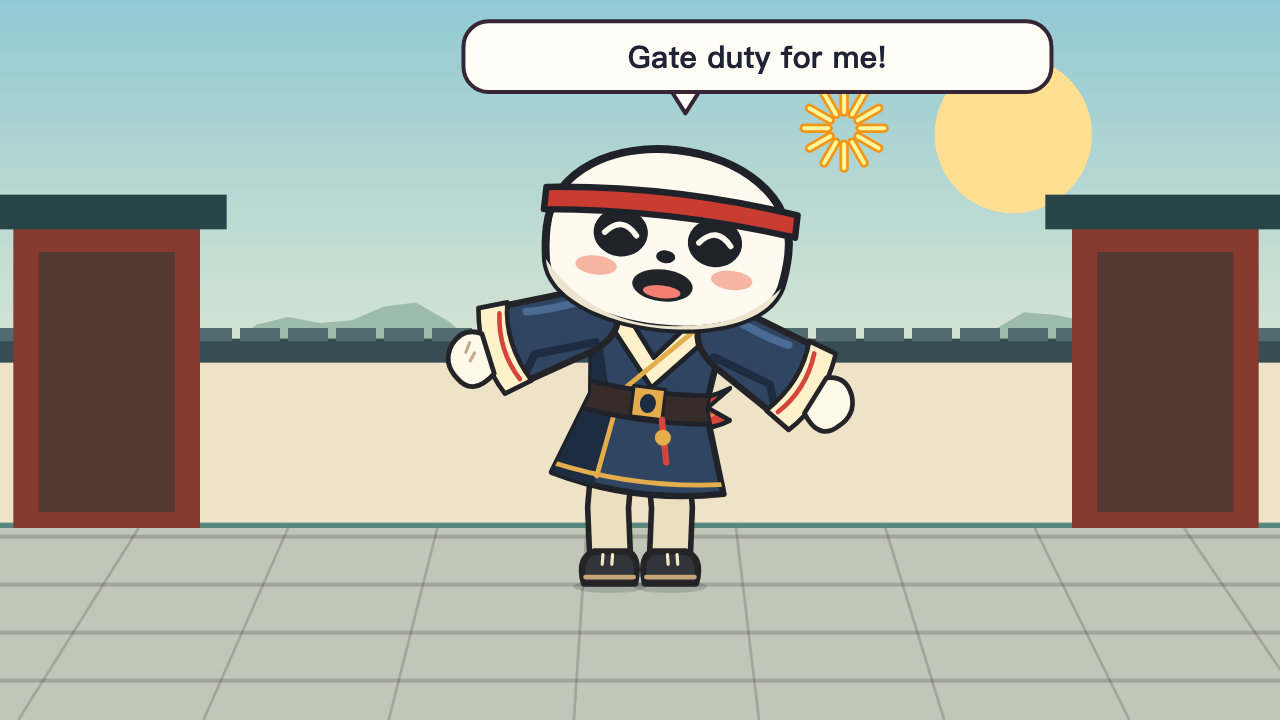}
\caption{\textit{Behind the Hundred-Tael Job}. The applicant arrives for the salary, trains, checks the vacancy, and ends up guarding the gate. Frames at 1.588, 10.667, 23.400, and 50.532\,s.}
\label{fig:story}
\end{figure}

A round-four agent turned a boxing assignment into a comedy. A scroll serves as a job notice. Seeing a salary of a hundred taels, the applicant trains for a guard job before reading the reverse. The vacancy is for a bookkeeper. He eventually becomes a guard at one tenth of the advertised pay (Figure~\ref{fig:story}).

The 36-beat work runs for 52.88 seconds, including 10.8 seconds of practice. The agent reserved time in the story and wrote an auxiliary script that read the start and end of each beat and populated the arm, head, scale, and performance layers. The script specified the sequence of punches and the closing pose. The engine blended actions, solved poses, rendered artwork, and checked the result. Recompiling the story alone would lose this choreography.

\paragraph{A revision without an error report.}
In the first cut, a persistent left guard kept the arm extended when the character ducked to protect his head. After inspecting key frames and their neighbors, the agent split the guard layer from 9.38--20.08 seconds into two intervals, 9.38--14.48 and 16.76--20.08 seconds, with adjusted fades. The lower layer could now bring the left arm up to protect the head during the crouch.

\begin{figure}[!htb]
\centering\small
\setlength{\tabcolsep}{2pt}
\begin{tabular}{@{}rccc@{}}
 & Crouching guard (15.50\,s) & Rising (16.50\,s) & After guard returns (17.80\,s)\\[2pt]
Initial & \raisebox{-.5\height}{\includegraphics[width=.26\linewidth,viewport=322 65 920 648,clip]{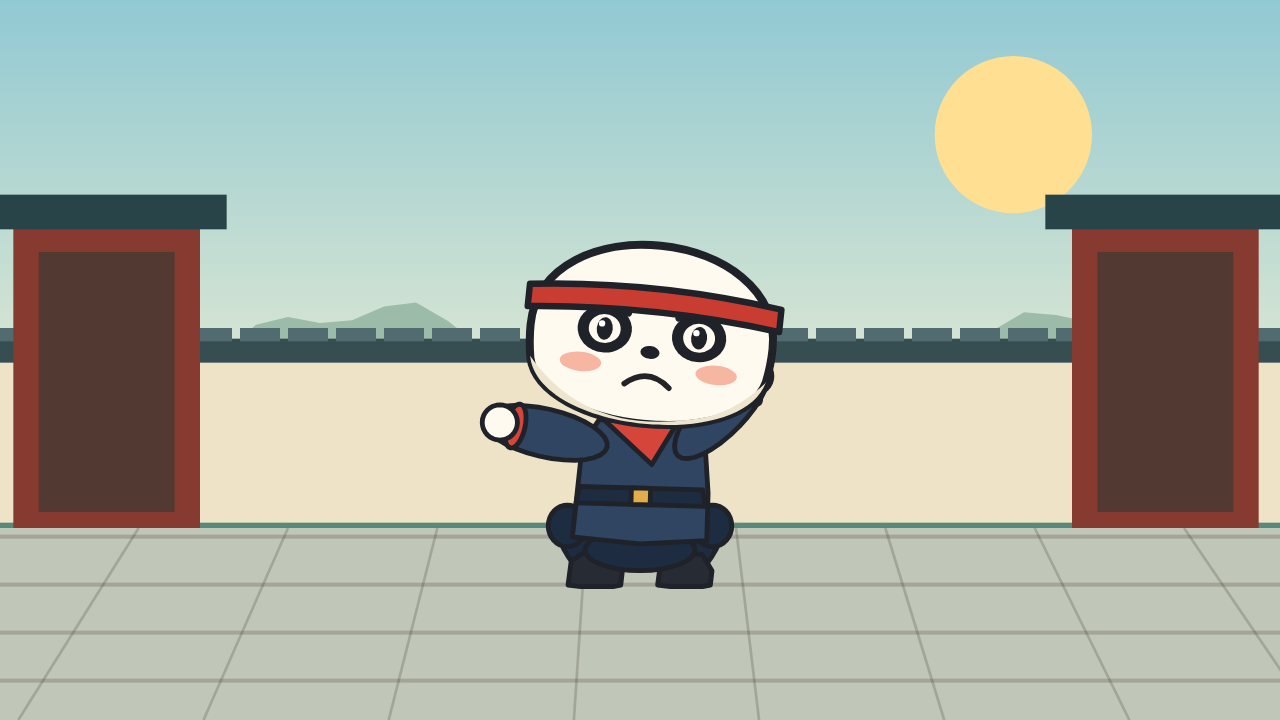}} & \raisebox{-.5\height}{\includegraphics[width=.26\linewidth,viewport=322 65 920 648,clip]{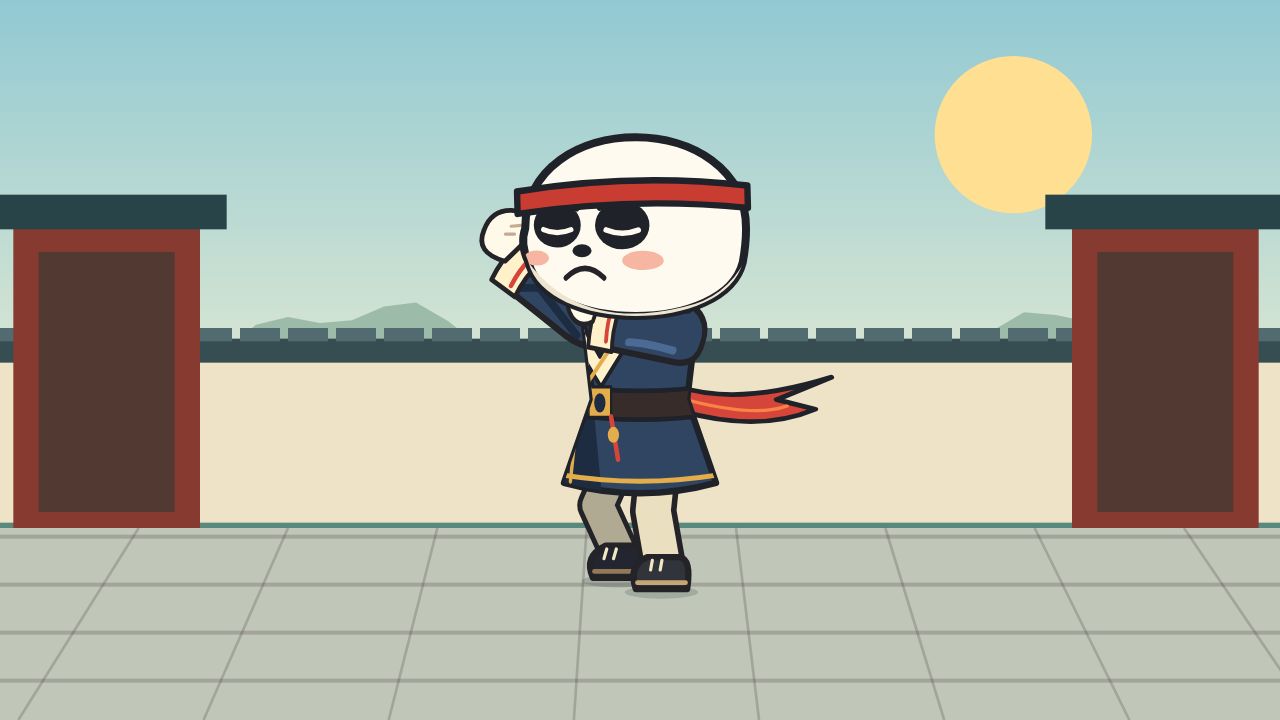}} & \raisebox{-.5\height}{\includegraphics[width=.26\linewidth,viewport=322 65 920 648,clip]{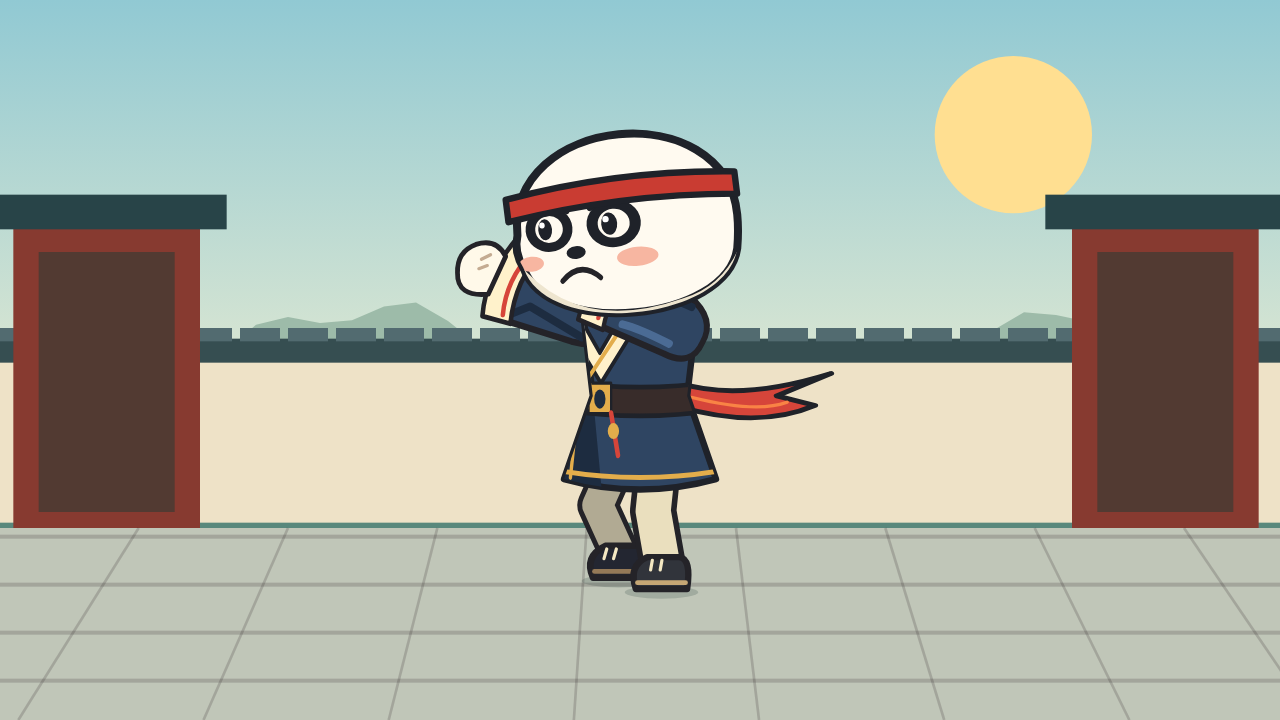}}\\[2pt]
Revised & \raisebox{-.5\height}{\includegraphics[width=.26\linewidth,viewport=322 65 920 648,clip]{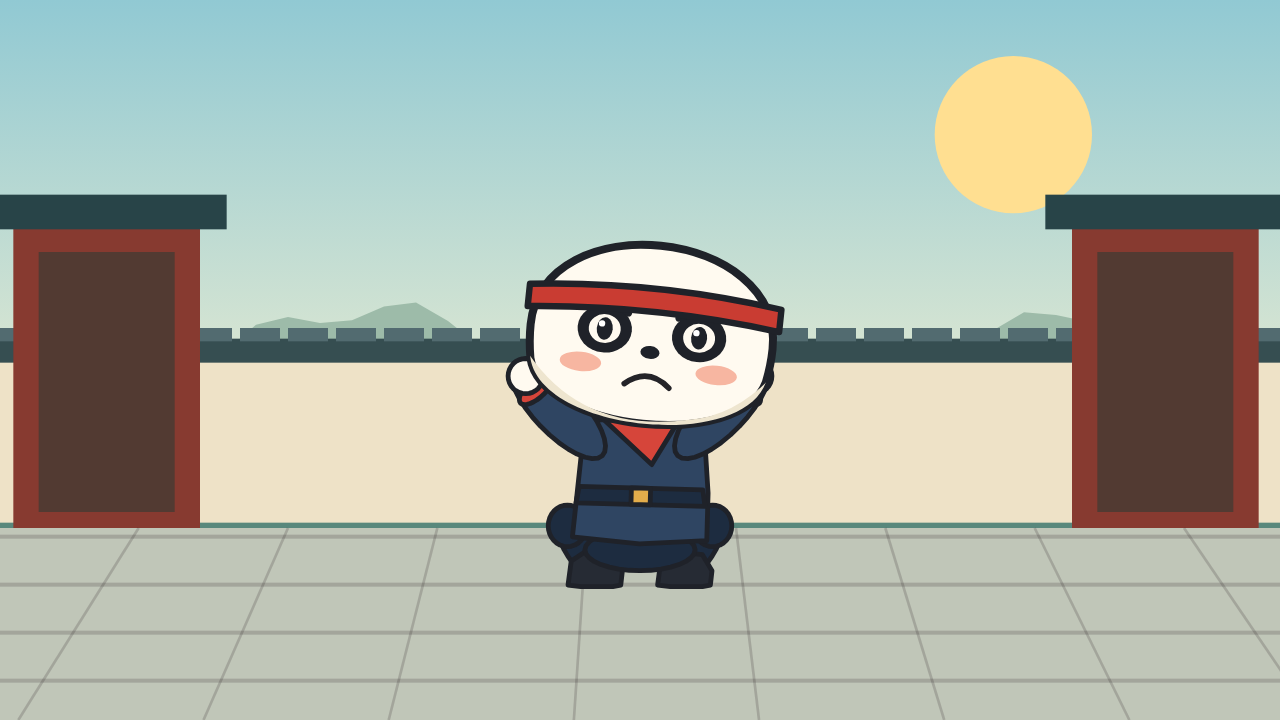}} & \raisebox{-.5\height}{\includegraphics[width=.26\linewidth,viewport=322 65 920 648,clip]{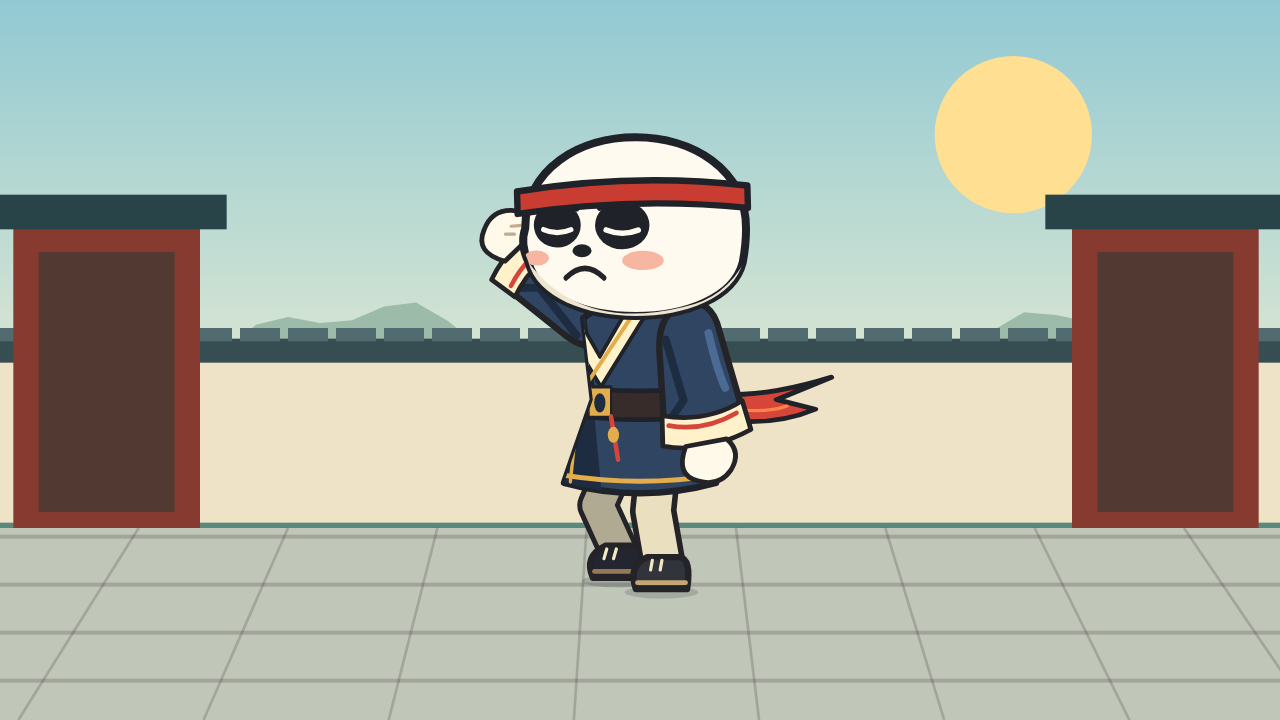}} & \raisebox{-.5\height}{\includegraphics[width=.26\linewidth,viewport=322 65 920 648,clip]{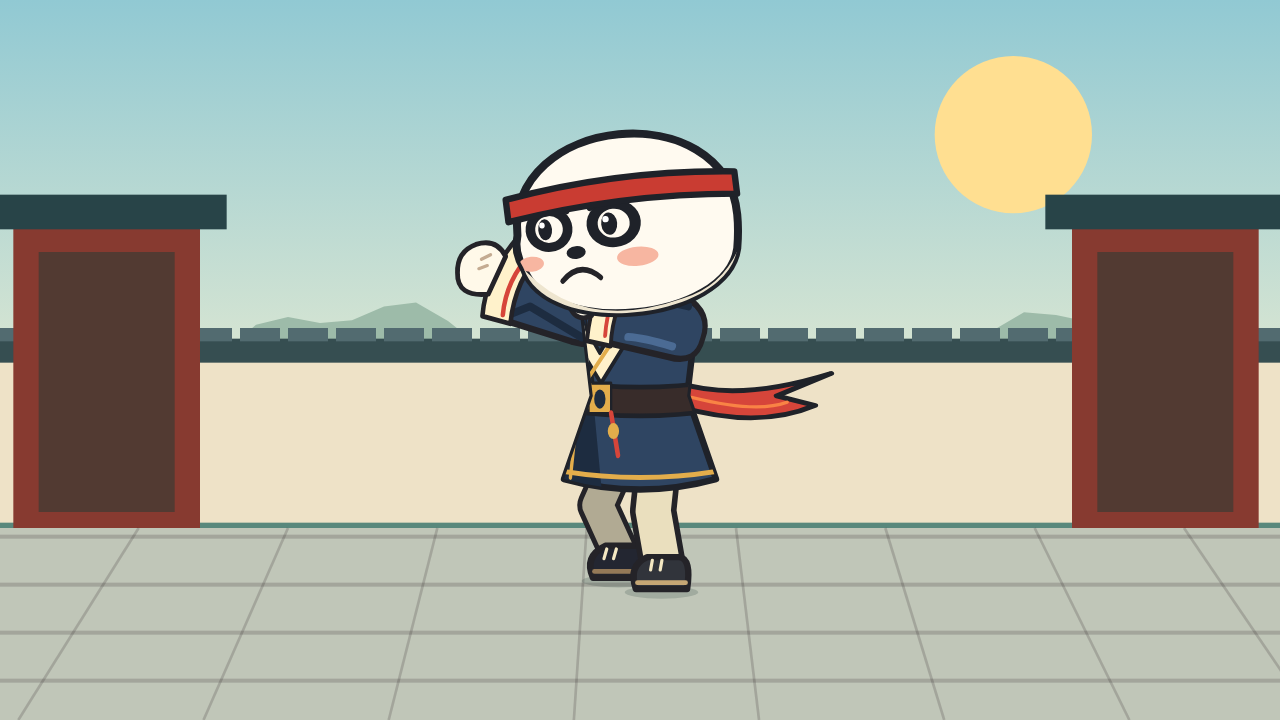}}\\[2pt]
\end{tabular}
\caption{Matching crops before and after the guard edit. Suspending the layer reveals the crouch and rise underneath. At right, the guard is active again but the wrists differ.}
\label{fig:edit}
\end{figure}

We compared the two saved works after excluding the guard entries. Every remaining field matched. Both cuts passed the render checks with zero hard errors and zero items flagged for review. The visual comparison in Figure~\ref{fig:edit} answers two questions. The first two columns show whether the edit reveals the intended pose; the third tests whether restoring the guard also restores the original pose at that instant.

\clearpage

\paragraph{Why did the wrist change after the guard returned?}
We paired all 36 beat captures and 22 action captures by timestamp. With $\tau=2$ in Eq.~\eqref{eq:pixels}, 15 of 58 pairs differed. The 20 samples before the first fade-out matched, and all five during the release, crouch, and fade-in changed. Once the guard had faded back in, both versions assigned the left arm to the same gesture at full weight. All ten pairs in this interval still differed. The 23 pairs after the layer ended matched (Table~\ref{tab:changes}).

\begin{table}[!htb]
\centering\small
\caption{Archived pairs grouped post hoc by the start of fade-out, the end of the second fade-in, and the end of the layer. Intervals are half-open. A change means $N_2>0$.}
\label{tab:changes}
\begin{tabular}{@{}lrrr@{}}
\toprule
Period & Time (s) & Pairs & Changed pairs\\
\midrule
Before the first fade-out & $[0,14.22)$ & 20 & 0\\
Release, crouch, and fade-in & $[14.22,17.16)$ & 5 & 5\\
Resumed guard & $[17.16,20.08)$ & 10 & 10\\
Rest of the film & $[20.08,52.88)$ & 23 & 0\\
\bottomrule
\end{tabular}
\end{table}

The guard is a periodic left-arm motion at $0.1\times$ speed. Each layer starts its own clock. At work time $t=17.80$ seconds, the two layers therefore sample different points in the same gesture. The local playback times in seconds are
\[
\begin{aligned}
  u_{\mathrm{original}} &= 0.1(17.80 - 9.38)  &&= 0.842, \\
  u_{\mathrm{revised}}  &= 0.1(17.80 - 16.76) &&= 0.104.
\end{aligned}
\]
Evaluating the original sampler at those times gives left-arm angles of $120.33^\circ$ and $108.33^\circ$, matching the saved readings. Wrist positions differ by 15.49 stage units.

The brief required the guard to return but did not prescribe its phase. We therefore report the difference without classifying it as an error or extrapolating the archived sample fraction to the whole film.

\clearpage
\section{Discussion and Conclusion}\label{sec:discussion}
\paragraph{Local edits and phase.}
After the guard had faded back in, the left wrists in the two cuts still differed by 15.49 stage units. Both versions assigned the left arm to the guard gesture at full weight; what differed was the gesture's phase. Splitting the guard layer had started a new local clock, so the revised arm sampled an earlier point of the gesture than the original. The finger press behaved differently: it followed one step and returned control to the underlying action at the end of its window. An edit can name its target exactly---one part, one interval---while its outcome spreads through constraint propagation, local clocks, and phase. Whether a revision must preserve a gesture's function, its precise phase, or both is a decision the author has to state. The saved states allowed us to trace the difference to the restart of the gesture's local clock.

\paragraph{Tracing a frame back to an action.}
A beat identifies the controlling track and the parts it can affect. From a sampled pose, an agent can inspect the active layers, their local times, and the spatial relations that produced the frame, because identifiers persist in the saved work and the spatial state comes from the evaluated snapshot used for rendering. The diagnosis then points to different revisions. An unreachable grip calls for a change to the target or staging. A valid but hidden gesture may call for a new viewpoint; increasing the arm displacement in that case risks breaking contact without improving the composition.

\paragraph{Limits of the checks.}
The scroll in the boxing short reads \scrollInscription{} (\emph{secret manual}), yet the dialogue treats it as a job notice. Stable contact and a clear view of the lettering only make the mismatch easier to see. Both guard versions likewise passed the automatic checks; watching the cut prompted the revision.

\paragraph{Scope of the evidence.}
The trials cover a limited range of styles, mostly one performer interacting with the environment. Agents could write additional choreography scripts. Reuse requires compatible ports and artwork: deforming a mesh cannot supply a missing back view, and rotating an arm about the shoulder cannot reproduce independent elbow motion. The transfer experiments cover fixed positions, explicit ports, and at most two active instances. We did not measure audience comprehension, comparative authoring effort, or complex ensemble motion.

\paragraph{Interactive characters.}
An interactive application could reuse the part hierarchy, contact queries, and mapping from screen points to deformed surfaces. Live input raises a timing problem. For anticipatory gaze the engine samples head and neck controls about 24\,ms ahead and eye controls 88\,ms ahead, with smoothing on both sides of the sample. An authored timeline supplies these values; a player has yet to issue the corresponding commands. A live implementation would need causal filtering, prediction, or explicit delay. Interruptions would also require a policy for retaining action clocks, contact, and secondary motion. Seeking in a film can reconstruct a prior pose; a game would also have to decide which events can be replayed and which must take effect only once. Our evidence is for an authored timeline: real-time input, interruption, and frame budgets under multiple active characters remain unmeasured.

\paragraph{Conclusion.}
Vibe-Anime Engine lets authors and agents stage whole-body actions, refine a part at a named phase, and query the spatial state used to render the result. The model covers a swimming jellyfish built around a moving bead, a finger press retimed across five performers, and a cup transferred to a mechanical gripper. A rendered performance retains its executable structure: it can be recast, one action can be adjusted, and an anomalous frame can be traced back to the staging decision that produced it. Continued editing after the first finished cut is a basic capability of the representation.

\clearpage
\appendix
\section{Experimental Setup and Evaluation Protocol}\label{app:records}
\small
\raggedright
The studio, command line, and agents use one evaluator in the engine implementation. Table~\ref{tab:records} lists the main tests. Works recur across groups, so frame counts are reported separately.

\paragraph{Materials.}
We used Node.js 24.6.0 for state checks and Chrome 159.0.8154.58 or 159.0.8154.59 for canvas readback. The 11 silent shorts contain 14,520 decoded frames at $1280\times720$ and 30 frames/s, totaling 484 seconds. Only the revised boxing cut counts toward this total. The pickup and dual-prop queries are illustrative probes outside the production and handoff counts.

\paragraph{Protocol.}
We vary one condition at a time in controlled tests. Omitting a target from both renders tests whether it accounts for an image difference. Disabling one deformation effect measures its contribution. Removing foreground can reveal a hidden change. Reversing order, clearing the target, or deleting the occluder challenges a prior occlusion diagnosis. In Eq.~\eqref{eq:pixels}, $\tau=0$ tests exact pixel identity and $\tau=2$ tolerates small channel differences. Section~\ref{sec:evidence} gives sampling intervals and resolutions.

\begin{table}[!htb]
\centering\small
\caption{Sample sizes and objectives of the main experiments.}
\label{tab:records}
\renewcommand{\arraystretch}{1.15}
\begin{tabular}{@{}>{\raggedright\arraybackslash}p{.34\linewidth}>{\raggedright\arraybackslash}p{.24\linewidth}>{\raggedright\arraybackslash}p{.34\linewidth}@{}}
\toprule
Experiment & Scale & Validation goal \\
\midrule
Non-humanoid object construction & 5 assembly stages, 192 frames & Structural extension and local control \\
Step-relative binding & 5 character models & Fingertip and step interval after reload \\
Finger press on canvas & 260 frames (52 per model) & Image changes inside and outside step two \\
Control effectiveness & 48 windows & Realized motion under constraints \\
Multi-view control & 272 combinations & Geometric effect and composited visibility \\
Cross-instance object handoff & 7 projects, 672 frames & Contact, ownership, and continuity \\
Agent-driven animation production & 11 shorts, 484 seconds & Production and revision of finished films \\
\bottomrule
\end{tabular}
\end{table}

\paragraph{Pairing and replay.}
For the guard revision, we compared project fields excluding the guard layers, matched the original $1280\times720$ PNGs by millisecond timestamp, and checked the left-arm angle at 17.80 seconds against the original sampler. Table~\ref{tab:changes} uses post hoc intervals. For the cup pickup, we queried both sides of the event. For the dual-prop example, we called \api{inspectFrameState} on the effective side after reloading and recompiling separately, retaining the reported precision. The step test queried \api{tap} after serialization and reload. For handoffs, we matched three sets of JSON records by scene name and input digest. Figure~\ref{fig:pass} and Table~\ref{tab:transfer} use the final run.

\paragraph{Code and Data Availability.}
The development repository is private. It contains the engine source, character assets, and selected experimental records. The original videos, frame captures, and full logs are not publicly distributed.

\paragraph{Statement on the Use of Artificial Intelligence.}
During the preparation of this paper, artificial intelligence tools were used to assist with structural organization, initial drafting, English translation, and archive verification. The author reviewed and revised all generated content and bears full responsibility for the final manuscript.

\clearpage
\small
\renewcommand{\refname}{References}
\bibliographystyle{plain}
\bibliography{refs}

\begin{thebibliography}{10}

\bibitem{bai2026parse}
Yinuo Bai, Peijun Xu, Kuixiang Shao, Yuyang Jiao, Jingxuan Zhang, Kaixin Yao,
  Jiayuan Gu, and Jingyi Yu.
\newblock {PARSE}: Part-aware relational spatial modeling.
\newblock \href{https://arxiv.org/abs/2603.07704}{arXiv:2603.07704}, 2026.

\bibitem{cudlenco2026worlds}
Nicolae Cudlenco, Mihai Masala, and Marius Leordeanu.
\newblock Authoring for living worlds: Tool-constrained {LLM} agents for
  executable multi-actor scenarios.
\newblock \href{https://arxiv.org/abs/2604.10383}{arXiv:2604.10383}, 2026.

\bibitem{spineRuntime}
{Esoteric Software}.
\newblock {Spine}: In depth.
\newblock \href{https://esotericsoftware.com/spine-in-depth}{Spine
  documentation}.
\newblock Sections on skins, bounding boxes and weights. Accessed 2026-12-16.

\bibitem{gleicher1998retarget}
Michael Gleicher.
\newblock Retargetting motion to new characters.
\newblock In {\em Proceedings of SIGGRAPH}, pages 33--42, 1998.
\newblock
  \href{https://doi.org/10.1145/280814.280820}{doi:10.1145/280814.280820}.

\bibitem{kovar2002foot}
Lucas Kovar, John Schreiner, and Michael Gleicher.
\newblock Footskate cleanup for motion capture editing.
\newblock In {\em ACM SIGGRAPH/Eurographics Symposium on Computer Animation},
  pages 97--104, 2002.
\newblock
  \href{https://doi.org/10.1145/545261.545277}{doi:10.1145/545261.545277}.

\bibitem{li2021accessory}
Jingyi Li, Wilmot Li, Sean Follmer, and Maneesh Agrawala.
\newblock Automated accessory rigs for layered {2D} character illustrations.
\newblock In {\em Proceedings of the 34th Annual ACM Symposium on User
  Interface Software and Technology (UIST)}, pages 1100--1108, 2021.
\newblock
  \href{https://doi.org/10.1145/3472749.3474809}{doi:10.1145/3472749.3474809}.

\bibitem{live2d2023hitarea}
{Live2D Inc.}
\newblock Hit test.
\newblock
  \href{https://docs.live2d.com/en/cubism-sdk-tutorials/hittest/}{Live2D Cubism
  SDK Tutorials}.
\newblock Bounding-box and triangle hit-test modes. Accessed 2026-12-16.

\bibitem{mccann2009local}
James McCann and Nancy~S. Pollard.
\newblock Local layering.
\newblock {\em ACM Transactions on Graphics}, 28(3), 2009.
\newblock Article 84.
  \href{https://doi.org/10.1145/1531326.1531390}{doi:10.1145/1531326.1531390}.

\bibitem{riveDataBinding}
{Rive}.
\newblock Data binding and state machine transitions.
\newblock \href{https://rive.app/docs/runtimes/data-binding}{Rive
  documentation}.
\newblock Runtime data binding;
  \href{https://rive.app/docs/editor/state-machine/transitions}{state-machine
  transitions} conditioned on view-model properties. Accessed 2026-12-16.

\bibitem{sarkar2025vibe}
Advait Sarkar and Ian Drosos.
\newblock Vibe coding: Programming through conversation with artificial
  intelligence.
\newblock In {\em Proceedings of the 36th Annual Conference of the Psychology
  of Programming Interest Group}, 2025.
\newblock \href{https://arxiv.org/abs/2506.23253}{arXiv:2506.23253}.

\bibitem{sederberg1986ffd}
Thomas~W. Sederberg and Scott~R. Parry.
\newblock Free-form deformation of solid geometric models.
\newblock In {\em Proceedings of SIGGRAPH}, pages 151--160, 1986.
\newblock \href{https://doi.org/10.1145/15922.15903}{doi:10.1145/15922.15903}.

\bibitem{smith2023animateddrawings}
Harrison~Jesse Smith, Qingyuan Zheng, Yifei Li, Somya Jain, and Jessica~K.
  Hodgins.
\newblock A method for animating children's drawings of the human figure.
\newblock {\em ACM Transactions on Graphics}, 42(3), 2023.
\newblock Article 32.
  \href{https://doi.org/10.1145/3592788}{doi:10.1145/3592788}.

\bibitem{sun2025spiritus}
Qirui Sun, Yunyi Ni, Teli Yuan, Jingjing Zhang, Fan Yang, Zhihao Yao, and
  Haipeng Mi.
\newblock {Spiritus}: An {AI}-assisted tool for creating {2D} characters and
  animations.
\newblock \href{https://arxiv.org/abs/2503.09127}{arXiv:2503.09127}, 2025.

\bibitem{trinh2026omniscribble}
Hien Trinh, Tan-Hiep To, and Trung-Nghia Le.
\newblock {OmniScribble}: Mixed-initiative authoring of animated sketches
  through inspectable and repairable {AI} decisions.
\newblock \href{https://arxiv.org/abs/2611.04284}{arXiv:2611.04284}, 2026.

\bibitem{tseng2024keyframer}
Tiffany Tseng, Ruijia Cheng, and Jeffrey Nichols.
\newblock {Keyframer}: Empowering animation design using large language models.
\newblock \href{https://arxiv.org/abs/2402.06071}{arXiv:2402.06071}, 2024.

\bibitem{unitySpriteResolver}
{Unity Technologies}.
\newblock Sprite resolver.
\newblock
  \href{https://docs.unity3d.com/Packages/com.unity.2d.animation@13.0/api/UnityEngine.U2D.Animation.SpriteResolver.html}{Unity
  2D Animation Package Documentation}.
\newblock Category and label based sprite reference switching. Accessed
  2026-12-16.

\bibitem{yu2026animaster}
Ruiqi Yu, Dekun Qian, Jiale Xu, Sizhe Cheng, Yize Li, Xiangyang Wu, Zhiguang
  Zhou, Wei Chen, and Yong Wang.
\newblock {AniMaster}: From story texts to animated videos via cinematic script
  generation and interactive authoring.
\newblock \href{https://arxiv.org/abs/2609.00346}{arXiv:2609.00346}, 2026.

\bibitem{zhang2025anime}
Lisai Zhang, Baohan Xu, Siqian Yang, Mingyu Yin, Jing Liu, Chao Xu, Siqi Wang,
  Yidi Wu, Yuxin Hong, Zihao Zhang, Yanzhang Liang, and Yudong Jiang.
\newblock {AniME}: Adaptive multi-agent planning for long animation generation.
\newblock \href{https://arxiv.org/abs/2508.18781}{arXiv:2508.18781}, 2025.

\end{thebibliography}
\end{document}